\documentclass[
 aip,
 cha,
 amsmath,amssymb,
 reprint,
]{revtex4-2}

\usepackage[utf8]{inputenc}
\usepackage[T1]{fontenc}
\usepackage{mathptmx}
\usepackage{graphicx}
\graphicspath{{./figures/}}
\usepackage{dcolumn}
\usepackage{bm}
\usepackage{mathtools}
\usepackage{amsthm}
\usepackage{booktabs}
\usepackage{xcolor}
\usepackage{hyperref}
\usepackage{algorithm}
\usepackage{algpseudocode}

\newcommand{\dd}{\mathrm{d}}

\newcommand{\cL}{\mathcal{L}}
\newcommand{\cK}{\mathcal{K}}
\newcommand{\excl}[1]{{\backslash \hspace{-0.5em} #1}}
\newcommand{\E}{\mathbb{E}}
\newcommand{\R}{\mathbb{R}}

\newtheorem{theorem}{Theorem}
\newtheorem{proposition}{Proposition}

\theoremstyle{remark}

\theoremstyle{definition}

\begin{document}

\title{Koopman Estimation of Liang--Kleeman Information Flow for Nonlinear Stochastic Systems}

\author{Kewei Huang}
\affiliation{School of Data Science, Fudan University, Shanghai 200433, China}

\author{X. San Liang}
\affiliation{Department of Atmospheric and Oceanic Sciences, Fudan University, Shanghai 200438, China}
\email{xsliang@fudan.edu.cn}
\affiliation{The Artificial Intelligence Department, Division of Frontier Research, Southern Marine Laboratory, Zhuhai 528478, China}

\author{Antonio Navarra}
\affiliation{Centro Euromediterraneo sui Cambiamenti Climatici, Bologna, Italy}
\affiliation{Department of Biological, Geological, and Environmental Sciences (BIGEA), University of Bologna, Bologna, Italy}

\date{\today}

\begin{abstract}
Quantifying causation and uncertainty transfer among variables plays a central
role in the study of nonlinear dynamical systems, and the Liang--Kleeman information flow
provides a rigorous formalism for these tasks. So far, closed-form formulas have been obtained, and data-based estimators are available for linear systems. Although recent extensions can yield a fully nonlinear estimator once the structure of the drift, diffusion, and conditional-expectation are specified, a unified data-driven estimator of subspace-wise
information flow for nonlinear systems is still lacking. In this study, starting from Liang's
freeze operation, we derive an exact source-frozen Koopman-generator identity.
To make the identity computable, we develop a \textbf{K}oopman operator-based
\textbf{N}onlinear \textbf{I}nformation-\textbf{F}low (KNIF) estimator by
projecting the source-frozen Koopman operator onto a tensor-product dictionary and estimating
the target-conditioned source moments induced by the projected source
integral. As a validation, on the stochastic potential system benchmark, KNIF tracks reference curves in
nonlinear-drift, multiplicative-noise, and mixed settings, and improves over
the multivariate linear estimator when nonlinear or state-dependent diffusion
effects are active. This estimator has also been applied to a real financial market problem. 
On the daily VIX and S\&P~500 data over 2005--2025, the same
pipeline gives a positive volatility-feedback direction, whereas the linear
additive-noise formula may yield the opposite sign.
\end{abstract}

\maketitle

\begin{quotation}
\end{quotation}

\section{Introduction}
\label{sec:introduction}

Quantifying directional dependence in dynamical systems is a central problem
in many disciplines such as climate science, neuroscience, economics, and complex systems at large.
Unlike correlation or mutual information, a causal measure should reveal not only that two subspaces are related, but also which one
drives the other.  Most practical causality inference tools approach this task
through statistical or probabilistic diagnostics of how the future distribution
of one variable changes when the past or present state of another variable is
conditioned, perturbed, or reconstructed.  These include prediction-based
criteria~\cite{granger1969investigating}, information-theoretic conditional
dependence~\cite{schreiber2000measuring}, 
state-space reconstruction and
sensitivity analysis~\cite{sugihara2012detecting}, and graph-constrained
conditional-independence tests on large nonlinear time
series~\cite{runge2019detecting}.  

Information flow approaches the same problem from the entropy evolution of
dynamical systems.  It was first introduced by
X. S. Liang and R. Kleeman in a heuristic way for two-dimensional deterministic systems as
an entropy-rate decomposition between dynamical components
\cite{liang2005information}. 
This formalism encountered problems in an attempt to be extended to higher dimensional systems or stochastic systems. It was until 2016 when the snag that had stuck the formalism was circumvented, where the Theorem  III.1 of Liang (2016)\cite{liang2016information} played a key role. With the aid of the Frobenius-Perron operator, the theory was then successfully generalized to multidimensional deterministic maps, continuous-time deterministic systems, and
stochastic dynamical systems, leading to a rigorous multidimensional
information-flow formalism
\cite{liang2008information,liang2016information}. 
In this
formalism, the source variables are held fixed as parameters in an auxiliary
frozen system, the remaining variables evolve, and the change in the target
entropy rate gives the very information flow.  
This construction yields
a physically interpretable and asymmetric quantity, and it satisfies the
nil-causality property in the sense that a structurally absent source-to-target
dependence gives zero flow.  For linear stochastic systems, the formula reduces
to efficient covariance-and-drift expressions \cite{Liang2014}, which have
been widely used in applications
across climate science, neuroscience, economics, quantum mechanics, and beyond, including climate
change attribution~\cite{stips2016causal,docquier2024drivers}, soil
moisture--precipitation coupling~\cite{sun2025causal,hagan2019time,takaya2025influence},
brain connectivity~\cite{cong2023altered,hristopulos2019disrupted},
financial contagion~\cite{lu2023causal}, interpretable machine
learning~\cite{tyrovolas2023information}, quantum
information~\cite{yi2022quantum}, to name a few.

The general multidimensional theory gives an explicit density-level formula
for information flow.  For an \(n\)-dimensional stochastic system
\(\dd \mathbf{x}=F(\mathbf{x})\dd t+B(\mathbf{x})\dd \mathbf{w}\), with 
\(F\) being the drift and \(G=BB^\top\) the diffusion tensor, we consider the
Lebesgue density $\rho$ of the ensemble law induced by the random initial condition
and stochastic forcing.  Let
\(\rho_{2\mid1}(x_2\mid x_1,t)\) denote the conditional density of coordinate
\(x_2\) given coordinate \(x_1\) at time \(t\), and let \(\rho_{\excl{2}}(\mathbf{x}_{\excl{2}},t)\) denote the
marginal density of \(\mathbf{x}_{\excl{2}}=(x_1,x_3,\ldots,x_n)\).
Liang's density-level expression for the information flow from \(x_2\) to
\(x_1\) at time \(t\) is\cite{liang2016information}
\begin{align}
T_{2\to1}(t)&=
-\int_{\R^n}
\rho_{2\mid1}(x_2\mid x_1,t)
\frac{\partial(F_1\rho_{\excl{2}})}{\partial x_1}
\dd \mathbf{x}
\nonumber\\
&\quad
+\frac{1}{2}\int_{\R^n}
\rho_{2\mid1}(x_2\mid x_1,t)
\frac{\partial^2(G_{11}\rho_{\excl{2}})}{\partial x_1^2}
\dd \mathbf{x} .
\label{eq:intro_liang2016_formula}
\end{align}
For an unknown
system, direct evaluation of $T_{2\to1}$ requires explicit access to, or estimation of, the
drift \(F\), the diffusion amplitude \(B\) or tensor \(G\), the relevant
marginal and conditional densities, and their derivatives.  Thus the rigorous
definition is general, but its direct data-driven use remains tied to a
demanding modeling and density-estimation problem (except for the linear formalism\cite{Liang2014}, which is concise, and made nonparametric and free of these problems).

Recent work by Pires, Docquier, and Vannitsem addressed this difficulty through
the Causal Sensitivity Method (CSM)~\cite{pires2024general}.  Starting from the
Liang density-level formula, their formulation evaluates the required terms by
estimating target-conditioned expectations of the drift and diffusivity
components, together with the corresponding target-coordinate sensitivity
derivatives.  This provides a practical nonlinear route once the dynamical
terms and the required conditional-expectation functions and derivatives can be
specified or estimated.  An algorithmic gap that remains is how to obtain a
purely data-driven, unified estimator that learns the relevant nonlinear
evolution from transition-pair data and computes subspace-wise information flow.

The goal of this paper is to close this gap for finite-dimensional nonlinear
systems through a source-frozen Koopman representation and its
finite-dictionary estimator.
In the following, 
Section~\ref{sec:background} provides the finite-dimensional stochastic setting, and reviews
the Koopman generator method, and information flow theory.  Section~\ref{sec:theory} derives the general information-flow
formula and its Koopman-generator representation.  In section~\ref{sec:method}, the theoretical formula is turned into the tensor-product moment estimator. It is then validated with a stochastic gradient model, and applied to a real-world financial problem (section~\ref{sec:applications}). This study is concluded in section~\ref{sec:conclusion}.


\section{Background}
\label{sec:background}

This section briefly introduces the concepts used throughout the paper.  We
first state the stochastic dynamical system, then recall the Koopman generator
on observables and its Frobenius--Perron dual on densities, and finally give a brief review of  information flow as established in a rigorous sense through a freeze
operation with the aid of Frobenius-Perron operator\cite{liang2016information}.

\subsection{Euclidean stochastic dynamics}
\label{subsec:background_dynamics}

Let \(\mathbf{x}_t\in\R^n\) solve the It\^o stochastic differential equation (SDE)
\begin{equation}
    \dd \mathbf{x}_t = F(\mathbf{x}_t)\dd t
    + B(\mathbf{x}_t)\dd \mathbf{w}_t,
    \label{eq:full_sde}
\end{equation}
where \(F:\R^n\to\R^n\) is the drift, \(B:\R^n\to\R^{n\times m}\) is the
diffusion coefficient, and \(\mathbf{w}_t\) is an \(m\)-dimensional Brownian motion.
Both \(F\) and \(B\) may depend on the full state \(\mathbf{x}_t\). We write
\begin{equation}
    G(\mathbf{x})=B(\mathbf{x})B(\mathbf{x})^\top
\end{equation}
for the diffusion covariance.

At time \(t\), the ensemble law of \(\mathbf{x}_t\) is assumed to admit a Lebesgue
density \(\rho(\mathbf{x},t)\) on \(\R^n\).  All marginal, conditional, and joint
densities below are ordinary Euclidean densities.  This is the setting used by
the theoretical formula, the estimator, and the experiments in this paper.
Throughout the theoretical development, bold lowercase symbols denote state
vectors or stochastic processes, while unbolded lowercase symbols denote scalar
coordinates.  Uppercase \(X_k\) is reserved for observed transition samples in
Sec.~\ref{sec:method}.

We use index sets to denote coordinate subspaces: for
\(\alpha\subset\{1,\ldots,n\}\), \(\mathbf{x}_\alpha\) denotes the coordinates indexed
by \(\alpha\), while \(\mathbf{x}_{\excl{\alpha}}\) denotes the complementary
coordinates.  Subscripts on state variables, densities, and coefficient blocks
therefore indicate the selected coordinate subspace.  In contrast,
\(\excl{\alpha_s}\) in a subscript continues to denote the complementary
coordinate block.   Throughout the information-flow discussion, the source and target index sets
\(\alpha_s\) and \(\alpha_r\) are disjoint.  The marginal
density on \(\mathbf{x}_\alpha\) is written \(\rho_\alpha\), and for two subspaces
\(\alpha_r\) and \(\alpha_s\) we use
\begin{equation}
    \rho_{\alpha_s\mid\alpha_r}(\mathbf{x}_{\alpha_s}\mid\mathbf{x}_{\alpha_r},t)
    =
    \frac{
        \rho_{\alpha_r\alpha_s}(\mathbf{x}_{\alpha_r},\mathbf{x}_{\alpha_s},t)
    }{
        \rho_{\alpha_r}(\mathbf{x}_{\alpha_r},t)
    },
    \label{eq:conditional_density_background}
\end{equation}
whenever the denominator is positive.  This is the ordinary conditional
density of \(\mathbf{x}_{\alpha_s}\) given \(\mathbf{x}_{\alpha_r}\) in the finite-dimensional
Euclidean state space.  

\subsection{Koopman operators and generators}
\label{subsec:background_koopman}

The Koopman operator~\cite{koopman1931hamiltonian,mezic2005spectral,navarra2021} acts on
observables rather than on states.  For an observable \(h:\R^n\to\R\), the
Markov semigroup associated with Eq.~\eqref{eq:full_sde} is
\begin{equation}
    (\cK_\tau h)(\mathbf{x})
    =
    \E[\,h(\mathbf{x}_{t+\tau})\mid \mathbf{x}_t=\mathbf{x}\,].
\end{equation}
Its infinitesimal generator is
\begin{equation}
    \cL h(\mathbf{x})
    =
    \lim_{\tau\downarrow 0}
    \frac{(\cK_\tau h)(\mathbf{x})-h(\mathbf{x})}{\tau},
    \label{eq:koopman_generator_definition}
\end{equation}
whenever the limit exists.  For the SDE in Eq.~\eqref{eq:full_sde}, the
generator has the usual backward Kolmogorov form
\begin{equation}
    \cL h(\mathbf{x})
    =
    F(\mathbf{x})\cdot\nabla h(\mathbf{x})
    +
    \frac12 G(\mathbf{x}):\nabla^2 h(\mathbf{x}),
    \label{eq:backward_generator}
\end{equation}
where \(M:N=\mathrm{Tr}(M^\top N)\).  The important point for this present study is
linearity: although the state dynamics may be nonlinear, \(\cL\) is a linear
operator on observables. This is precisely the same as what we have used before, i.e., the Fokker-Planck equation and Frobenius-Perron operator, which are adjointed to the Koopman operator.
A finite dictionary of observables therefore gives a
finite-dimensional projected generator, which can be learned from data.

\subsection{Information flow}
\label{subsec:background_liang}

Information flow in the rigorous sense as established in Liang (2016)\cite{liang2016information} is an entropy-rate comparison between two evolutions of
the target marginal, with one evolution generated with frozen dynamics (see below).  Fix two disjoint subspaces, the target
\(\alpha_r\) and the proposed source \(\alpha_s\).   Under the full dynamics, all
components evolve together. Different from Pearl's intervention\cite{Pearl2009}, Liang's comparison does not delete the proposed
source from the system.  Instead, it freezes the source dynamics while
retaining the realized source value as a parameter; across the ensemble, this
parameter is still distributed according to the full law at the comparison
time.  If the source components help determine the uncertainty of the target,
the target entropy rate should change under this source-frozen,
ensemble-averaged comparison.  Liang (2016)\cite{liang2016information} hence arrived at an explicit expression for this change
in entropy rate~\cite{liang2016information}, namely, the rate of {\em information flow}, which is consistent with that in Liang and Kleeman (2005)\cite{liang2005information}.

We first obtain the target entropy under the full system.  The marginal
density of the target is obtained by integrating out all coordinates except
\(\mathbf{x}_{\alpha_r}\):
\begin{equation}
    \rho_{\alpha_r}(\mathbf{y},t)
    =
    \int_{\R^{n-|\alpha_r|}}
        \rho(\mathbf{x},t)\,
    \dd \mathbf{x}_{\excl{\alpha_r}},
    \qquad
    \mathbf{y}=\mathbf{x}_{\alpha_r}.
    \label{eq:target_marginal_density}
\end{equation}
The uncertainty of the target is measured by its marginal entropy
\begin{equation}
    S_{\alpha_r}(t)
    =
    -\int_{\R^{|\alpha_r|}}
        \rho_{\alpha_r}(\mathbf{y},t)\log\rho_{\alpha_r}(\mathbf{y},t)
    \dd \mathbf{y} .
    \label{eq:target_entropy}
\end{equation}
This entropy changes because the full density \(\rho(\mathbf{x},t)\) evolves under the
joint dynamics of all components.

To isolate the contribution of \(\alpha_s\), by Liang's construction the
full evolution is compared with a frozen auxiliary evolution.  Fix the initial time
\(t\).  For a realized source value \(\mathbf{x}_{\alpha_s}\) at that time, the
auxiliary system holds \(\mathbf{x}_{\alpha_s}\) fixed as a parameter and evolves only
the remaining coordinates \(\mathbf{x}_{\excl{\alpha_s}}\) over an evolution time
\(\tau\):
\begin{equation}
    \begin{aligned}
    \dd \mathbf{x}_{\excl{\alpha_s}}(\tau; \mathbf{x}_{\alpha_s})
    &=
    F_{\excl{\alpha_s}}
    \bigl(
        \mathbf{x}_{\excl{\alpha_s}}(\tau; \mathbf{x}_{\alpha_s}),
        \mathbf{x}_{\alpha_s}
    \bigr)\dd\tau
    \\
    &\quad+
    B_{\excl{\alpha_s}}
    \bigl(
        \mathbf{x}_{\excl{\alpha_s}}(\tau; \mathbf{x}_{\alpha_s}),
        \mathbf{x}_{\alpha_s}
    \bigr)\dd \mathbf{w}_\tau .
    \end{aligned}
    \label{eq:background_frozen_system}
\end{equation}
Here \(F_{\excl{\alpha_s}}\) and \(B_{\excl{\alpha_s}}\) denote the rows of the
drift and diffusion corresponding to all components except the source.  \(\mathbf{x}_{\excl{\alpha_s}}\) evolves in the non-source coordinates, whereas
the realized source value \(\mathbf{x}_{\alpha_s}\) enters the coefficients as a
parameter, not as an evolved variable.

And we introduce a leading prefix \({}^{\excl{\mathbf{x}_{\alpha_s}}}\) to denote the freeze
operation at a fixed source value \(\mathbf{x}_{\alpha_s}\).  Its action on the
Koopman generator is
\begin{align*}
    \bigl({}^{\excl{\mathbf{x}_{\alpha_s}}}\!\cL\bigr)h(z)
    &=
    F_{\excl{\alpha_s}}(\mathbf{x}_{\alpha_s}+z)
    \cdot\nabla_{\excl{\alpha_s}}h(z)\\
    &\quad+
    \frac12
    G_{\excl{\alpha_s}\excl{\alpha_s}}(\mathbf{x}_{\alpha_s}+z)
    :\nabla_{\excl{\alpha_s}}^2h(z),
\end{align*}
where \(z\in\R^{n-|\alpha_s|}\).  Thus the source value selects a parameterized
family of auxiliary generators.  It is fixed within each auxiliary evolution,
but remains an integration variable when the resulting quantity is contracted
over the full ensemble.  Derivatives are taken only with respect to \(z\). It's worth noting that the term ``frozen'' therefore does not mean replacing the source by a single
deterministic value for the entire ensemble.  At the initial time \(t\), the source
coordinate is still random across ensemble members, so the frozen construction
is a family of auxiliary evolutions, one for each realized value of
\(\mathbf{x}_{\alpha_s}\).  Within each auxiliary evolution the source is held constant,
and over the ensemble a mathematical expectation of the resulting quantity is taken according to the
full law at time \(t\).  At \(\tau=0\), the frozen comparison starts from the
same non-source marginal induced by \(\rho(\mathbf{x},t)\), not from a conditional
simulation of \(\mathbf{x}_{\excl{\alpha_s}}\) given \(\mathbf{x}_{\alpha_s}\).  This
initialization is what produces the pair \(\rho_{\excl{\alpha_s}}\) and
\(\rho_{\alpha_s\mid\alpha_r}\) in the final information-flow formula.

Let
\(\widetilde{\rho}_{\alpha_r}(\mathbf{x}_{\alpha_r},\tau;\mathbf{x}_{\alpha_s})\) denote
the target marginal produced by the freeze comparison at source value
\(\mathbf{x}_{\alpha_s}\) after time \(\tau\), where the source coordinates \(\mathbf{x}_{\alpha_s}\) are not removed or marginalized
out: they are held fixed as parameters in the auxiliary dynamics.
By compatible initialization,
\(\widetilde{\rho}_{\alpha_r}(\mathbf{x}_{\alpha_r},0;\mathbf{x}_{\alpha_s})
=\rho_{\alpha_r}(\mathbf{x}_{\alpha_r},t)\).  The corresponding frozen target pseudo-entropy
functional is written
\begin{equation}
    \widetilde{S}_{\alpha_r}(t+\tau)
    =
    -\int
        \rho(\mathbf{x},t+\tau)
        \log
        \widetilde{\rho}_{\alpha_r}
        (\mathbf{x}_{\alpha_r},\tau; \mathbf{x}_{\alpha_s})
    \dd \mathbf{x} .
    \label{eq:frozen_target_pseudo_entropy}
\end{equation}
The outer integral keeps the full ensemble law at the initial time \(t\); only the
logarithmic factor is produced by the frozen dynamics.  This object is Liang's
freeze-comparison functional, not the Shannon entropy of an independent
autonomous system.  Keeping the outer average in full-state notation makes the
full and frozen entropy rates directly comparable at \(\tau=0\).  When the
pseudo-entropy rate is differentiated, the product rule gives two terms: the
outer full density evolves under the full system, while the logarithmic frozen
marginal evolves under the frozen system.  The full-system term is identical to
the one obtained by differentiating the full target entropy
\(S_{\alpha_r}(t)\), so it cancels in the difference
\(\dd S_{\alpha_r}/\dd \tau-\dd\widetilde{S}_{\alpha_r}/\dd \tau\).  What
remains is the contribution of the frozen dynamics to the conditional density
\(\rho_{\alpha_s\mid\alpha_r}\); Sec.~\ref{sec:theory} expresses this remainder
as the source-frozen Koopman generator identity.

The information flow from \(\alpha_s\) to \(\alpha_r\) is then, by Liang (2016)\cite{liang2016information}, the
difference between the full target entropy rate and the target pseudo-entropy rate
under the \(\alpha_s\)-frozen comparison:
\begin{equation}
    T_{\alpha_s\to\alpha_r}(t)
    =
    \left.
    \frac{\dd S_{\alpha_r}(t+\tau)}{\dd \tau}
    -
    \frac{\dd\widetilde{S}_{\alpha_r}(t+\tau)}{\dd \tau}
    \right|_{\tau=0}.
    \label{eq:liang_entropy_difference}
\end{equation}
If freezing \(\alpha_s\) does not change the target entropy rate, then the
information flow from \(\alpha_s\) to \(\alpha_r\) is zero.  If the two rates
differ, the difference measures the directional contribution of the source
subspace to the uncertainty evolution of the target.  Formally, a positive
value means that the presence of the source dynamics increases the
entropy-growth rate of the target. 

\section{Koopman Representation of Information Flow}
\label{sec:theory}

We now establish the source-frozen Koopman-generator representation of
information flow for general nonlinear stochastic systems.
The derivation follows a similar route by  Liang (2016)\cite{liang2016information} with Frobenius-Perron operator. As will be seen soon, while it is difficult in evaluating the freeze operation therein, the evaluation in the Koopman framework is straightforward.
The main object is the ensemble density \(\rho(\mathbf{x},t)\), taken with respect to
Lebesgue measure on \(\R^n\).
We assume sufficient regularity: the relevant densities are smooth, the target
marginal is positive on the support of the conditional density, boundary terms
vanish, and the differentiations under the integral sign below are justified.

\subsection{Source-frozen Koopman operator and generator}
\label{subsec:frozen_generator}

Fix an ordered pair of disjoint subspaces \(\alpha_s\to\alpha_r\).  The
\(\alpha_s\)-frozen dynamics is the auxiliary dynamics introduced in
Sec.~\ref{subsec:background_liang}: the components \(\mathbf{x}_{\alpha_s}\) are held
fixed as parameters, and only the complementary components
\(\mathbf{x}_{\excl{\alpha_s}}\) are evolved.  For a fixed source value, we use
the freeze operation introduced in Sec.~\ref{subsec:background_liang}.  Recall
that the frozen SDE is
\begin{equation}
    \begin{aligned}
    \dd \mathbf{x}_{\excl{\alpha_s}}(\tau; \mathbf{x}_{\alpha_s})
    &=
    F_{\excl{\alpha_s}}
    \bigl(
        \mathbf{x}_{\excl{\alpha_s}}(\tau; \mathbf{x}_{\alpha_s}),
        \mathbf{x}_{\alpha_s}
    \bigr)\dd\tau
    \\
    &\quad+
    B_{\excl{\alpha_s}}
    \bigl(
        \mathbf{x}_{\excl{\alpha_s}}(\tau; \mathbf{x}_{\alpha_s}),
        \mathbf{x}_{\alpha_s}
    \bigr)\dd \mathbf{w}_\tau,
    \end{aligned}
    \label{eq:frozen_sde}
\end{equation}
where \(F_{\excl{\alpha_s}}\) and \(B_{\excl{\alpha_s}}\) are the rows of the
drift and diffusion corresponding to the non-source coordinates.  The source
value \(\mathbf{x}_{\alpha_s}\) is held fixed as a parameter of this auxiliary
system; the semicolon in
\(\mathbf{x}_{\excl{\alpha_s}}(\tau;\mathbf{x}_{\alpha_s})\) is used only to remind the
reader of this parametric dependence.  For an observable \(h(\mathbf{x})\), the
source-frozen Koopman operator is the Markov--Koopman semigroup
\[
    \bigl({}^{\excl{\mathbf{x}_{\alpha_s}}}\!\cK_\tau\bigr)h
    (\mathbf{x}_{\excl{\alpha_s}};\mathbf{x}_{\alpha_s})
    =
    \E\!\left[\,h(\mathbf{x}_{\excl{\alpha_s}}(\tau;\mathbf{x}_{\alpha_s});\mathbf{x}_{\alpha_s})
    \mid \mathbf{x}_{\excl{\alpha_s}}(0;\mathbf{x}_{\alpha_s})=\mathbf{x}_{\excl{\alpha_s}}\,\right].
\]
Its infinitesimal generator, which we will call the source-frozen Koopman generator henceforth, is

\begin{equation}
\begin{aligned}
\bigl({}^{\excl{\mathbf{x}_{\alpha_s}}}\!\cL\bigr)h
(\mathbf{x}_{\excl{\alpha_s}};\mathbf{x}_{\alpha_s})
&=
F_{\excl{\alpha_s}}(\mathbf{x}_{\excl{\alpha_s}};\mathbf{x}_{\alpha_s})
\cdot\nabla_{\excl{\alpha_s}} h(\mathbf{x}_{\excl{\alpha_s}};\mathbf{x}_{\alpha_s})
\\
&\quad+
\frac12
G_{\excl{\alpha_s}\excl{\alpha_s}}(\mathbf{x}_{\excl{\alpha_s}};\mathbf{x}_{\alpha_s})
:
\nabla_{\excl{\alpha_s}}^2 h(\mathbf{x}_{\excl{\alpha_s}};\mathbf{x}_{\alpha_s}),
\end{aligned}
\label{eq:frozen_generator}
\end{equation}
%
where derivatives are taken only with respect to \(\mathbf{x}_{\excl{\alpha_s}}\).  No
derivative is taken with respect to the frozen source value
\(\mathbf{x}_{\alpha_s}\).  The conditional density
\(\rho_{\alpha_s\mid\alpha_r}(\mathbf{x}_{\alpha_s}\mid\mathbf{x}_{\alpha_r},t)\),
although displayed in block coordinates, is regarded as a function on \(\R^n\) by
making it constant in the remaining coordinates.  The freeze operation acts on
this full-state function, with the source-coordinate argument held fixed at
\(\mathbf{x}_{\alpha_s}\).

\subsection{Koopman representation of information flow}
\label{subsec:koopman_if_theorem}

With the source-frozen generator in hand, the information-flow identity follows
by comparing the full target entropy rate with the source-frozen target
pseudo-entropy rate.

\begin{theorem}[Koopman representation of information flow]
\label{thm:koopman_if}
Consider the It\^o SDE
\(\dd \mathbf{x}_t = F(\mathbf{x}_t)\dd t+B(\mathbf{x}_t)\dd \mathbf{w}_t\) in
Eq.~\eqref{eq:full_sde}, and let \(\rho(\cdot,t)\) denote the Lebesgue density of
the ensemble law.  Fix disjoint source and target subspaces \(\alpha_s\) and
\(\alpha_r\).   Assume the usual
smoothness, integrability, and boundary conditions under which the full and
frozen density evolutions are classical. Then the information flow
from \(\alpha_s\) to \(\alpha_r\), i.e.,
Eq.~\eqref{eq:liang_entropy_difference}, satisfies
\begin{equation}
    T_{\alpha_s\to\alpha_r}(t)
    =
    \int_{\R^n}
        \rho_{\excl{\alpha_s}}(\mathbf{x}_{\excl{\alpha_s}},t)\,
        \bigl({}^{\excl{\mathbf{x}_{\alpha_s}}}\!\cL\bigr)
        \rho_{\alpha_s\mid\alpha_r}(\mathbf{x}_{\alpha_s}\mid\mathbf{x}_{\alpha_r},t)
    \dd \mathbf{x} .
    \label{eq:koopman_if_full_state}
\end{equation}

\end{theorem}

\noindent\textbf{Proof sketch.}
 Write the target entropy in full-state
form,
\[
    S_{\alpha_r}(t)=-\int_{\R^n}\rho(\mathbf{x},t)\log\rho_{\alpha_r}(\mathbf{x}_{\alpha_r},t)\dd \mathbf{x}.
\]
Differentiating under the integral and using the full Fokker--Planck equation
\(\partial_t\rho=\cL^\ast\rho\) gives the full target entropy rate
\[
    \frac{\dd S_{\alpha_r}(t)}{\dd t}
    =
    -\int_{\R^n}\rho(\mathbf{x},t)\,\cL\log\rho_{\alpha_r}(\mathbf{x}_{\alpha_r},t)\dd \mathbf{x};
\]
the term obtained by differentiating \(\log\rho_{\alpha_r}\) vanishes because
the target marginal has unit mass.

For the frozen comparison, fix the source value \(\mathbf{x}_{\alpha_s}\) and evolve
only the complementary coordinates \(\mathbf{x}_{\excl{\alpha_s}}\), initialized from
the full non-source marginal \(\rho_{\excl{\alpha_s}}\).  The frozen target
pseudo-entropy is
\[
    \widetilde{S}_{\alpha_r}(t+\tau)
    =
    -\int_{\R^n}
        \rho(\mathbf{x},t+\tau)
        \log\widetilde{\rho}_{\alpha_r}(\mathbf{x}_{\alpha_r},\tau;\mathbf{x}_{\alpha_s})
    \dd \mathbf{x}.
\]
At \(\tau=0\), differentiating the outer full density reproduces the full-system
entropy-rate contribution above.  The remaining variation comes from the
logarithmic frozen marginal; after moving the frozen Fokker--Planck adjoint
\(\bigl({}^{\excl{\mathbf{x}_{\alpha_s}}}\!\cL\bigr)^\ast\) onto the conditional-density factor, this
contribution is
\[
    -\int_{\R^n}
        \rho_{\excl{\alpha_s}}(\mathbf{x}_{\excl{\alpha_s}},t)\,
        \bigl({}^{\excl{\mathbf{x}_{\alpha_s}}}\!\cL\bigr)
        \rho_{\alpha_s\mid\alpha_r}(\mathbf{x}_{\alpha_s}\mid\mathbf{x}_{\alpha_r},t)
    \dd \mathbf{x}.
\]
Subtracting the frozen pseudo-entropy rate from the full entropy rate cancels
the common full-system term and leaves Eq.~\eqref{eq:koopman_if_full_state}.
Appendix~\ref{app:proof_koopman_if} gives the full calculation.

Theorem~\ref{thm:koopman_if} is the source-frozen generator form of the Liang
entropy-rate formalism.  It makes the frozen source coordinate explicit as a
parameter of the auxiliary dynamics, while the backward generator acts on the
remaining coordinates.  For comparison with the classical density-level
formula, the same quantity can also be written in the forward form
\begin{align}
    T_{\alpha_s\to\alpha_r}(t)
    &=
    -\int_{\R^n}
        \rho_{\alpha_s\mid\alpha_r}\,
        \nabla_{\excl{\alpha_s}}\cdot
        \bigl(
            F_{\excl{\alpha_s}}\rho_{\excl{\alpha_s}}
        \bigr)
    \dd \mathbf{x}
    \notag\\
    &\quad
    +
    \frac12
    \int_{\R^n}
        \rho_{\alpha_s\mid\alpha_r}\,
        \bigl(
            G_{\excl{\alpha_s}\excl{\alpha_s}}
            \rho_{\excl{\alpha_s}}
        \bigr)
        :
        \nabla_{\excl{\alpha_s}}^2
    \dd \mathbf{x} .
    \label{eq:koopman_if_forward_form}
\end{align}

The forward form is useful for checking the classical density-level limit.

\begin{proposition}[Consistency with Liang's classical formulas]
\label{prop:liang_classical_recovery}
Set \(\alpha_s=\{2\}\),
\(\alpha_r=\{1\}\).  Then
Eq.~\eqref{eq:koopman_if_forward_form} reduces to
Eq.~\eqref{eq:intro_liang2016_formula}.  Moreover, if
\(F(\mathbf{x})=A\mathbf{x}\), \(B\) is constant, and the ensemble law is Gaussian, then
Eq.~\eqref{eq:koopman_if_full_state} reduces to
\begin{equation}
    T_{\alpha_s\to\alpha_r}(t)
    =
    \mathrm{Tr}\!\bigl(
        A_{\alpha_r\alpha_s}
        \Sigma_{\alpha_s\alpha_r}
        \Sigma_{\alpha_r\alpha_r}^{-1}
    \bigr).
    \label{eq:linear_gaussian_recovery}
\end{equation}
\end{proposition}

\noindent\emph{Proof sketch.}
The first claim is obtained by substituting
\(\alpha_s=\{2\}\), \(\alpha_r=\{1\}\), and
\(\nabla_{\excl{\alpha_s}}=(\partial_{x_1},\partial_{x_3},\ldots,\partial_{x_n})\)
into Eq.~\eqref{eq:koopman_if_forward_form}.  Since
\(\rho_{2\mid 1}(x_2\mid x_1)\) depends only on \((x_1,x_2)\), integration by parts
eliminates all derivatives in the complementary coordinates and leaves exactly
Eq.~\eqref{eq:intro_liang2016_formula}.  The linear-Gaussian reduction is the
standard closed-form specialization and is proved in
Appendix~\ref{app:linear_gaussian_recovery}.

\section{KNIF Estimator}
\label{sec:method}

The previous section gave the density-level identity for general finite-dimensional It\^o systems
\(\dd \mathbf{x}_t=F(\mathbf{x}_t)\dd t+B(\mathbf{x}_t)\dd \mathbf{w}_t\).
This section turns that identity into a
Koopman operator-based nonlinear information-flow (KNIF) estimator from transition pairs
\[
    (X_k,X_k^+),\qquad k=1,\ldots,N,
    \qquad X_k,X_k^+\in\R^n,
\]
sampled from an input-state law \(\pi\).  The response interval is
\(\Delta t\).  When both a sample index and a coordinate subspace appear, we
write \((X_k)_\alpha\) and \((X_k^+)_\alpha\) for the selected subvectors.

KNIF uses an EDMD-style finite-dimensional Koopman projection
\cite{williams2015data,schmid2010dynamic,klus2020gedmd,navarra2021}.  Dictionary features
are evaluated on transition pairs, and the source-frozen Koopman generator
action is estimated by least squares in feature space.
The main approximation is finite-dimensional projection: the
source-frozen Koopman generator and the target-conditioned source moment induced by the
integral over \(\mathbf{x}_{\alpha_s}\) in Eq.~\eqref{eq:koopman_if_full_state} are both represented in finite dictionaries.
All implementation details not needed for the main construction are deferred
to Appendix~\ref{app:implementation}.

\subsection{Subspace dictionaries}
\label{subsec:product_dictionary}

Let the state be partitioned into disjoint source/target candidate subspaces,
\[
    \mathbf{x}=(\mathbf{x}_{\alpha_1},\ldots,\mathbf{x}_{\alpha_p}).
\]
For each subspace choose a local dictionary
\begin{equation}
    \phi^{(\alpha_r)}(\mathbf{x}_{\alpha_r})
    =
    \left(
        \phi^{(\alpha_r)}_0(\mathbf{x}_{\alpha_r}),\ldots,
        \phi^{(\alpha_r)}_{M_{\alpha_r}-1}(\mathbf{x}_{\alpha_r})
    \right)^\top,
    \ \  \phi^{(\alpha_r)}_0\equiv 1 .
    \label{eq:local_dictionary}
\end{equation}
Here the parenthetical superscript \((\alpha_r)\) is only a block label for
the \(\alpha_r\)-local dictionary.
The full tensor-product dictionary is
\begin{equation}
    \Psi(\mathbf{x})
    =
    \phi^{(\alpha_1)}(\mathbf{x}_{\alpha_1})
    \otimes\cdots\otimes
    \phi^{(\alpha_p)}(\mathbf{x}_{\alpha_p}),
    \label{eq:full_product_dictionary}
\end{equation}
and, for a fixed source \(\alpha_s\), the non-source dictionary is
\begin{equation}
    \Psi_{\excl{\alpha_s}}(\mathbf{x}_{\excl{\alpha_s}})
    =
    \bigotimes_{r\neq s}\phi^{(\alpha_r)}(\mathbf{x}_{\alpha_r}).
    \label{eq:nonsource_dictionary}
\end{equation}
Including a constant feature is a dictionary-design choice used in this paper:
it lets the tensor product retain lower-order marginal features, e.g.
\(\{1,x\}\otimes\{1,y\}\) contains \(x\) and \(y\) as well as \(xy\).  It also
makes the embedding of target-only observables inside the non-source product
space immediate.  Thus the same construction covers both component-wise flow
and higher-dimensional subspace-wise flow; only the chosen partition and local
dictionaries change.

\subsection{Projected source-frozen Koopman generator}
\label{subsec:frozen_generator_projection}

The Koopman representation in Theorem~\ref{thm:koopman_if} requires the
source-frozen Koopman generator.  Fix a source \(\alpha_s\) and regard
\(\mathbf{x}_{\alpha_s}\) as the frozen value.  In the notation of the freeze
operation, the generator is written
\(\bigl({}^{\excl{\mathbf{x}_{\alpha_s}}}\!\cL\bigr)\).  It acts only on observables
of the non-source variables \(\mathbf{x}_{\excl{\alpha_s}}\), while its coefficients
may still depend on \(\mathbf{x}_{\alpha_s}\).  We first project this generator
action onto the non-source dictionary, obtaining a finite-dimensional matrix
family \(K(\mathbf{x}_{\alpha_s})\) satisfying
\begin{equation}
    \bigl({}^{\excl{\mathbf{x}_{\alpha_s}}}\!\cL\bigr)
    \Psi_{\excl{\alpha_s}}(\mathbf{x}_{\excl{\alpha_s}})
    \approx
    K(\mathbf{x}_{\alpha_s})
    \Psi_{\excl{\alpha_s}}(\mathbf{x}_{\excl{\alpha_s}}).
    \label{eq:frozen_projected_generator}
\end{equation}
Here \(K(\mathbf{x}_{\alpha_s})\in
\R^{M_{\excl{\alpha_s}}\times M_{\excl{\alpha_s}}}\), with
\(M_{\excl{\alpha_s}}=\prod_{q\neq s}M_{\alpha_q}\), is the finite-dimensional matrix
representation of the projected source-frozen generator at that source value.
Only after this projection do we expand the source dependence of the matrix
family in the source dictionary:
\begin{equation}
    K(\mathbf{x}_{\alpha_s})
    =
    \sum_{\ell=0}^{M_{\alpha_s}-1}
        \phi^{(\alpha_s)}_\ell(\mathbf{x}_{\alpha_s})K_\ell^{(\alpha_s)} .
    \label{eq:frozen_family_block_form}
\end{equation}
The matrices \(K_\ell^{(\alpha_s)}\) are therefore coefficient blocks of the
finite-dimensional matrix family \(K\), not separate
continuous generator blocks.  The parenthetical superscript
\((\alpha_s)\) is a source label, not a coordinate selection.  Each
\(K_\ell^{(\alpha_s)}\) maps the non-source feature vector \(\Psi_{\excl{\alpha_s}}\) to the projected
time derivative of the same non-source feature vector.

These blocks are learned directly from transition pairs.  Define
\[
    \Phi_{k,\excl{\alpha_s}}
    =
    \Psi_{\excl{\alpha_s}}((X_k)_{\excl{\alpha_s}}),
    \qquad
    Y_{k,\excl{\alpha_s}}
    =
    \frac{
        \Psi_{\excl{\alpha_s}}((X_k^+)_{\excl{\alpha_s}})
        -
        \Psi_{\excl{\alpha_s}}((X_k)_{\excl{\alpha_s}})
    }{\Delta t}.
\]
The direct frozen-block estimator solves
\begin{equation}
\label{eq:method_frozen_family_regression}
    \{\widehat K_\ell^{(\alpha_s)}\}
    =
    \operatorname*{argmin}_{\{K_\ell^{(\alpha_s)}\}}
    \frac1N
    \sum_{k=1}^N
    \left\|
        Y_{k,\excl{\alpha_s}}
        -
        \sum_{\ell=0}^{M_{\alpha_s}-1}
        \phi^{(\alpha_s)}_\ell((X_k)_{\alpha_s})
        K_\ell^{(\alpha_s)}
        \Phi_{k,\excl{\alpha_s}}
    \right\|_2^2.
\end{equation}
The finite-difference response \(Y_{k,\excl{\alpha_s}}\) is the empirical
generator response of the non-source dictionary.  The complementary block is
written as a subscript here to distinguish this feature label from the leading
freeze-operator notation \({}^{\excl{\mathbf{x}_{\alpha_s}}}\).

\subsection{Moment form of the information-flow functional}
\label{subsec:moment_estimator}

The key numerical step is to compute only the conditional expectations that
the information-flow formula requires after dictionary projection.  Fix an
ordered pair \(\alpha_s\to\alpha_r\).  After the source-frozen generator has
been projected to \(K\) and expanded as in
Eq.~\eqref{eq:frozen_family_block_form}, the integral over the source variable
in Eq.~\eqref{eq:koopman_if_full_state} produces
\begin{equation}
    \int
        \phi_\ell^{(\alpha_s)}(\mathbf{x}_{\alpha_s})
        \rho_{\alpha_s\mid\alpha_r}
        (\mathbf{x}_{\alpha_s}\mid\mathbf{x}_{\alpha_r})
    \dd \mathbf{x}_{\alpha_s}
    =
    q_\ell^{(\alpha_s\to \alpha_r)}(\mathbf{x}_{\alpha_r}).
    \label{eq:conditional_density_to_moment}
\end{equation}
Thus \(q_\ell^{(\alpha_s\to \alpha_r)}\) is precisely the conditional expectation
\(\E[\,\phi_\ell^{(\alpha_s)}(\mathbf{x}_{\alpha_s})\mid \mathbf{x}_{\alpha_r}\,]\)
that appears inside the projected information-flow formula.
This function depends only on the target subspace.  We represent it in the target dictionary and then extend it
trivially to the non-source variables as a non-source observable,
\[
    \widetilde q_\ell^{(\alpha_s\to \alpha_r)}(\mathbf{x}_{\excl{\alpha_s}})
    \approx
    \Psi_{\excl{\alpha_s}}(\mathbf{x}_{\excl{\alpha_s}})^\top c_\ell^{(\alpha_s,\alpha_r)}.
\]
Here \(\widetilde q_\ell^{(\alpha_s\to \alpha_r)}\) is constant in all
non-target, non-source variables; with the constant entries in the chosen
dictionaries, this extension is explicit.  The moment regression that estimates
\(c_\ell^{(\alpha_s,\alpha_r)}\) is given in
Appendix~\ref{app:moment_conditioning}.  The remaining average over the
non-source marginal is represented by the population feature mean
\[
    \mu_{\excl{\alpha_s}}
    =
    \int
        \Psi_{\excl{\alpha_s}}(\mathbf{x}_{\excl{\alpha_s}})
        \rho_{\excl{\alpha_s}}(\mathbf{x}_{\excl{\alpha_s}})
    \dd \mathbf{x}_{\excl{\alpha_s}}.
\]

The connection with Eq.~\eqref{eq:koopman_if_full_state} is now explicit.  The
continuous source-frozen generator is first projected onto the non-source
dictionary, giving the finite matrix family
\(K(\mathbf{x}_{\alpha_s})\).  The source dictionary is then
used only to expand this matrix family, as in
Eq.~\eqref{eq:frozen_family_block_form}.  For the \(\ell\)-th source moment,
embedding \(q_\ell^{(\alpha_s\to\alpha_r)}\) as
\(\widetilde q_\ell^{(\alpha_s\to\alpha_r)}
\approx\Psi_{\excl{\alpha_s}}^\top c_\ell^{(\alpha_s,\alpha_r)}\) gives the
projected action
\[
    \bigl({}^{\excl{\mathbf{x}_{\alpha_s}}}\!\cL\bigr)
    \widetilde q_\ell^{(\alpha_s\to\alpha_r)}
    (\mathbf{x}_{\excl{\alpha_s}})
    \approx
    \left(c_\ell^{(\alpha_s,\alpha_r)}\right)^\top
    K_\ell^{(\alpha_s)}
    \Psi_{\excl{\alpha_s}}(\mathbf{x}_{\excl{\alpha_s}}).
\]
Summing over \(\ell\) and averaging over
\(\rho_{\excl{\alpha_s}}(\mathbf{x}_{\excl{\alpha_s}},t)\) yields
\begin{align}
    T_{\alpha_s\to\alpha_r}(t)
    &=
    \int_{\R^n}
        \rho_{\excl{\alpha_s}}(\mathbf{x}_{\excl{\alpha_s}},t)\,
        \bigl({}^{\excl{\mathbf{x}_{\alpha_s}}}\!\cL\bigr)
        \rho_{\alpha_s\mid\alpha_r}
        (\mathbf{x}_{\alpha_s}\mid\mathbf{x}_{\alpha_r},t)
    \dd \mathbf{x}
    \nonumber\\
    &\hspace{-2.5em}\approx
    \int_{\R^{n-|\alpha_s|}}
        \rho_{\excl{\alpha_s}}(\mathbf{x}_{\excl{\alpha_s}},t)
        \sum_{\ell=0}^{M_{\alpha_s}-1}
        \left(c_\ell^{(\alpha_s,\alpha_r)}\right)^\top
        K_\ell^{(\alpha_s)}
        \Psi_{\excl{\alpha_s}}(\mathbf{x}_{\excl{\alpha_s}})
    \dd \mathbf{x}_{\excl{\alpha_s}}
    \nonumber\\
    &=
    \sum_{\ell=0}^{M_{\alpha_s}-1}
        \left(
            c_{\ell}^{(\alpha_s,\alpha_r)}
        \right)^\top
        K_\ell^{(\alpha_s)}
        \mu_{\excl{\alpha_s}}
    := T^D_{\alpha_s\to\alpha_r}.
    \label{eq:projected_population_target_method}
\end{align}
Since the projected integrand depends only on \(\mathbf{x}_{\excl{\alpha_s}}\),
the full-state average collapses to the non-source marginal integral.
The superscript \(D\) marks the dictionary-projected population quantity to
distinguish it from the analytic expression of information flow
\eqref{eq:koopman_if_full_state}.  In data, the population mean is replaced by
\[
    \widehat\mu_{\excl{\alpha_s}}
    =
    \frac1N
    \sum_{k=1}^N
        \Psi_{\excl{\alpha_s}}((X_k)_{\excl{\alpha_s}}).
\]
The estimator is therefore a contraction of three dictionary-level ingredients:
the source-frozen Koopman blocks \(K_\ell^{(\alpha_s)}\), the target-conditioned
source-moment coefficients \(c_\ell^{(\alpha_s,\alpha_r)}\), and the non-source
feature mean \(\mu_{\excl{\alpha_s}}\).  Replacing these by their empirical
counterparts gives the finite-sample substitution estimator
\begin{equation}
    \widehat T_{\alpha_s\to\alpha_r}
    =
    \sum_{\ell=0}^{M_{\alpha_s}-1}
        \left(
            \widehat c_{\ell}^{(\alpha_s,\alpha_r)}
        \right)^\top
        \widehat K_\ell^{(\alpha_s)}
        \widehat\mu_{\excl{\alpha_s}} .
    \label{eq:moment_if_estimator}
\end{equation}
This is the projected counterpart of the density-level formula.  It should be
interpreted as a dictionary-dependent approximation to the original formalism of Liang (2016)\cite{liang2016information}, not as a
full density reconstruction.

\subsection{Weak-action computation}
\label{subsec:weak_action_pointer}

Equation~\eqref{eq:projected_population_target_method}
states the estimator in its most transparent block form.  For computation, the
same contractions can be evaluated source-wise in a weak-action form.  For a
fixed source subspace \(\alpha_s\), one fits the action of the source-frozen
Koopman generator only against the target-conditioned moment directions needed for
Eq.~\eqref{eq:moment_if_estimator}.  This avoids materializing all
source-frozen Koopman blocks \(K_\ell^{(\alpha_s)}\) when many targets are
evaluated for the same source.  The experiments use this source-wise
implementation; its full
algorithm and equivalence to the block contraction are given in
Appendix~\ref{app:implementation}, Algorithm~\ref{alg:weak_action_knif}.

\section{Validation and application}
\label{sec:applications}

This section validates two claims: KNIF estimates component-wise information
flow accurately in nonlinear stochastic systems, and the same estimator
extends without modification to subspace sources.  A controlled potential
model adapted from Liang (2018)\cite{Liang2018}
and Pires et al. (2024)\cite{pires2024general} covers nonlinear drift with additive noise, state-dependent diffusion, and a mixed regime.  A
separate grouped-source benchmark checks subspace-wise estimation.  The
VIX/SP500 example then illustrates the same multiplicative-noise pipeline on
daily return and volatility data.

\subsection{Synthetic accuracy and subspace checks}
\label{subsec:pires_potential}

\paragraph{Synthetic estimators and metrics.}
All synthetic experiments estimate information flow from transition
pairs.  For the component-wise potential model, the known-model Causal
Sensitivity Method (CSM) is a high-sample conditional-moment evaluation of the
nonlinear formula \cite{pires2024general}; it is used as a numerical reference
whenever no closed-form curve is available.  Model Fitting followed by CSM (MF) fits the
drift and diffusivity on a model-aligned monomial class and then evaluates the
same nonlinear functional; in this benchmark it serves as a strong
model-aware baseline rather than a universal estimator.  The multivariate
linear approach (ML) is Liang's standard linear estimator~\cite{Liang2014};
in grouped form it uses \(\mathrm{Tr}(A_{ij}C_{ji}C_{ii}^{-1})\).  KNIF uses
the same transition pairs through a projected source-frozen Koopman generator
with a fixed degree-two product polynomial dictionary.  We report absolute
error against the analytic truth in S1 or the CSM reference in S2--S3.  Exact
regularization settings for the reported KNIF, CSM, and MF implementations are
listed in
Appendix~\ref{app:empirical_regularization}.

\paragraph{Validation with the stochastic potential system.}
We validate our estimator with the three-dimensional stochastic potential system studied by Liang\cite{Liang2018} and later by
Pires et~al.~\cite{pires2024general}.  Its potential is
\begin{equation}
    \begin{aligned}
    U(\mathbf{x})=\tfrac12\{&
    \alpha_{\mathrm{NL}}(x_1^2x_2^2+x_3^2x_2^2)
    +(x_1-\alpha_l x_2)^2 \\
    &+(x_2-\alpha_l x_3)^2
    +(x_3-\alpha_l x_1)^2\},
    \end{aligned}
    \label{eq:pires_potential}
\end{equation}
with drift \(F=-\nabla U\) and scalar diffusivity
\(G(\mathbf{x})=\alpha_m U(\mathbf{x})+b^2\).  Following the sensitivity settings in
\cite{pires2024general}, we vary one parameter at a time:
S1 varies \(\alpha_{\mathrm{NL}}\) with \(\alpha_l=0\) and
\(\alpha_m=0\), S2 varies \(\alpha_m\) with \(\alpha_l=0.5\) and
\(\alpha_{\mathrm{NL}}=0\), and S3 varies \(\alpha_{\mathrm{NL}}\) with
\(\alpha_l=0.5\) and \(\alpha_m=0.3\).  We report total information flow,
not separate deterministic and stochastic components.

\begin{figure*}[t]
    \centering
    \includegraphics[width=0.95\textwidth]{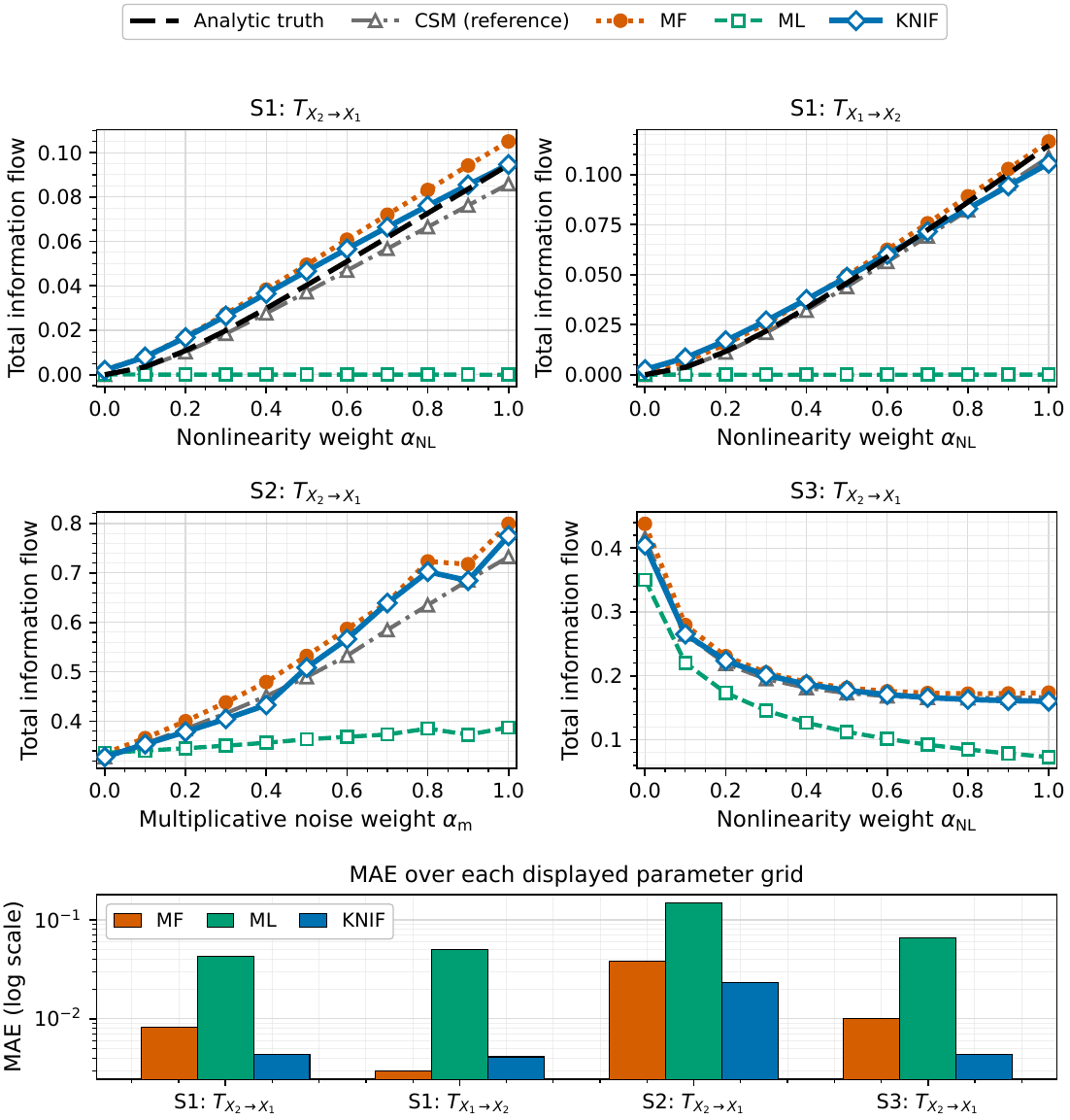}
    \caption{Information-flow estimates with the stochastic potential system
    benchmark.  S1 varies nonlinear drift under additive noise and includes an
    analytic truth curve; S2 varies multiplicative noise; S3 combines nonlinear
    drift and state-dependent diffusion.  CSM denotes the known-model Causal
    Sensitivity Method, MF denotes Model Fitting followed by CSM, ML is Liang's multivariate
    linear estimator, and KNIF is the estimator with a fixed degree-two
    product polynomial dictionary. The bottom panel reports MAE over the
    parameter grid of each displayed edge for MF, ML, and KNIF on a
    logarithmic scale; CSM is omitted from this error summary because it
    provides the reference in S2--S3.}
    \label{fig:pires_total_accuracy}
\end{figure*}

For S1, the additive-noise gradient structure gives a stationary density
\(\rho(\mathbf{x})\propto \exp\{-2U(\mathbf{x})/b^2\}\), and the nonzero flows reduce to
Gauss--Hermite density integrals.  These values are the truth curve in
Fig.~\ref{fig:pires_total_accuracy}; CSM is only a high-sample approximation
to it.  For S2 and S3, where the diffusivity is state-dependent, the reference
curve is the same long-run conditional-moment estimate.  MF and ML are
diagnostic references: MF shows the model-aligned nonlinear fit, while ML
shows the additive linear-Gaussian limit.

\paragraph{Result.}
Figure~\ref{fig:pires_total_accuracy} reports information-flow curves for
representative directed edges.  The two S1 panels show the additive-noise
case.  The analytic truth curve and the high-sample CSM curve are almost
indistinguishable, so the plotted disagreement mainly reflects estimator error
rather than a poor numerical reference.  KNIF follows the nonlinear
component-wise flows with a fixed generic dictionary, whereas ML captures only
the part that projects onto the linear-Gaussian closure.  MF is a successful
model-aware estimator and provides a strong baseline, particularly when its
function class is aligned with the underlying dynamics.  Across S1--S3, KNIF
tracks the nonlinear reference curves and achieves accuracy comparable to MF,
with lower MAE in three of the four reported cases; MF remains more accurate
for the S1 \(T_{X_1\to X_2}\) case.  The principal advantage of KNIF is therefore
not uniform superiority on component-wise benchmarks, but that the same
estimator applies to both component-wise and subspace-wise information flow
without fitting an explicit drift--diffusion model or reconstructing
conditional densities.  KNIF thus provides a unified data-driven framework for
Liang information-flow estimation in finite-dimensional nonlinear It\^o systems.

\begin{figure*}[t]
    \centering
    \includegraphics[width=0.75\textwidth]{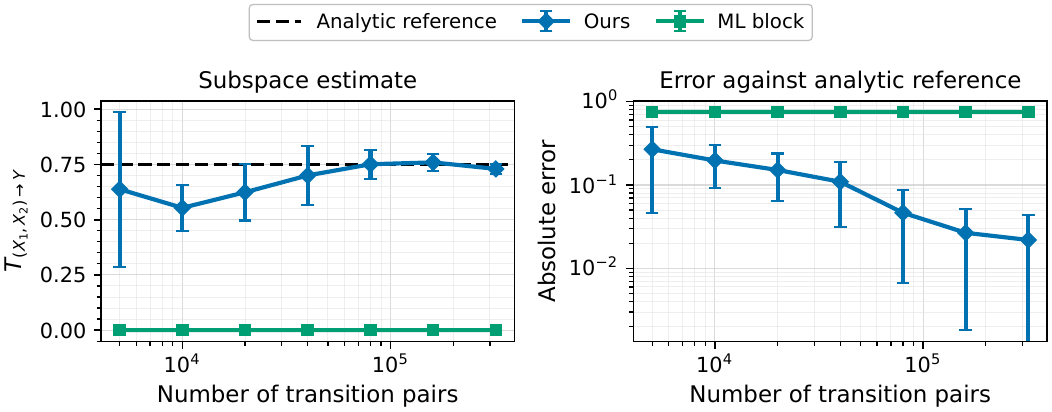}
    \caption{Subspace-wise information-flow check on a nonlinear
    product-source synthetic benchmark.  The dashed horizontal line marks the
    analytic value \(T_{(x_1,x_2)\to y}=0.75\).  KNIF uses a source-subspace
    dictionary that contains the product feature \(x_1x_2\); the linear block
    estimator uses only linear source features and therefore has no feature
    corresponding to the product-source interaction.}
    \label{fig:subspace_product_convergence}
\end{figure*}

\paragraph{Subspace check.}
We next apply the same estimator to a nonlinear subspace-wise information
flow with source \(S=(x_1,x_2)\) and target \(y\), generated by the
three-dimensional stochastic system
\[
    \begin{aligned}
        \dd x_1 &= -a_1 x_1\,\dd t + \sigma_1\,\dd W_1,\\
        \dd x_2 &= -a_2 x_2\,\dd t + \sigma_2\,\dd W_2,\\
        \dd y   &= (-a_y y + \beta x_1 x_2)\,\dd t + \sigma_3\,\dd W_3.
    \end{aligned}
\]
The source-to-target coupling is carried by the nonlinear product feature
\(x_1x_2\), so the sampling law together with the polynomial drift give the
analytic value \(T_{(x_1,x_2)\to y}=0.75\); the signal is therefore invisible
to the linear block estimator.
Figure~\ref{fig:subspace_product_convergence} reports convergence as the
number of transition pairs increases.  The left panel compares the estimated
flow itself with the analytic horizontal line; the right panel plots absolute
error on a logarithmic scale.  As the number of transition pairs grows, the
KNIF estimate moves toward the analytic grouped-source value and its error
decreases, while the linear block estimator stays close to zero because it has
no feature corresponding to the product-source interaction.  This example is
not meant to be a difficult stochastic model; it is a controlled check that
the estimator can target directly a nonlinear subspace-level flow as that in \cite{liang2022}.

Together, these controlled checks support the numerical claims needed for the
method: KNIF estimates nonlinear component-wise information flows in additive,
state-dependent-diffusion, and mixed regimes, and the same estimator applies
without modification to a subspace source.  We also test the dictionary
sensitivity in the supplementary benchmarks; see
Appendix~\ref{app:empirical_details}.  The mixed polynomial-plus-Fourier
dictionary is comparatively stable across the reported settings, but the
dictionary choice still affects both state recovery and information-flow
estimation.  This suggests that learned dictionary constructions, including
deep EDMD-type extensions, are a natural direction for improving scalability
and robustness.

\subsection{Real VIX/SP500 volatility feedback over the period 2005--2025}
\label{subsec:mult_real}
We illustrate the pipeline on daily volatility index and S\&P~500 returns over 2005--2025. The volatility index, or VIX for short, is often referred to as the market's fear gauge; it is used by investors to measure market risk. The goal is not to fit a particular option-pricing model, but to test whether
the source-frozen Koopman estimator can pick up a realistic volatility-feedback
channel directly from transition pairs.  The modeling reference and data
choices are described first; the estimated flow follows.
\paragraph{Modeling reference and pipeline.}
We do not assume that the observed market dynamics follow a specified
option-pricing model.  The modeling reference is only that many
price--volatility models have the same finite-dimensional diffusion form used
by the theory~\cite{heston1993closed,hagan2002sabr,grasselli2017,carrsun2007}.
For example, the Heston model writes
\[
    \frac{\dd S_t}{S_t}=\mu\dd t+\sqrt{V_t}\dd W^S_t,\qquad
    \dd V_t=\kappa(\theta-V_t)\dd t+\sigma\sqrt{V_t}\dd W^V_t,
\]
and the SABR model, written here in the same return/volatility notation, uses
\[
    \dd S_t=\sigma_t S_t^{\beta}\dd W^1_t,\qquad
    \dd\sigma_t=\nu\sigma_t\dd W^2_t,
\]
while the \(3/2\) stochastic-volatility model replaces the variance equation by
\[
    \dd V_t=\kappa V_t(\theta-V_t)\dd t+\xi V_t^{3/2}\dd W^V_t.
\]
The \(4/2\) model keeps a CIR-type variance factor but allows the return
volatility to combine \(\sqrt{V_t}\) and \(1/\sqrt{V_t}\) terms,
\[
    \frac{\dd S_t}{S_t}=\mu\dd t+
    \left(a\sqrt{V_t}+\frac{b}{\sqrt{V_t}}\right)\dd W^S_t .
\]
These examples differ in drift and diffusion coefficients, but they can all be
viewed locally as
\[
    \dd \mathbf{x}_t=F(\mathbf{x}_t)\dd t+B(\mathbf{x}_t)\dd \mathbf{w}_t ,
\]
possibly after choosing a low-dimensional state such as price/return and a
volatility proxy.  Rough-volatility models add non-Markovian memory
\cite{gatheral2018rough,eleuchrosenbaum2019}; our empirical calculation below
does not attempt to fit those parametric models.  Instead, we apply KNIF
directly to transition pairs of
\(\mathbf{x}_t=(r^{\text{SP}}_t,\log\mathrm{VIX}_t)\), using daily S\&P~500
log-returns and VIX closes over 2005--2025.  A local stationarity assumption
is used within each rolling window, so the window samples approximate the
input-state law for the estimator.  In each window, the same projected
source-frozen operator is learned from data and then evaluated on the VIX
source and return target, so the pipeline remains unchanged across market
regimes.

\begin{figure*}[t]
    \centering
    \includegraphics[width=0.85\textwidth]{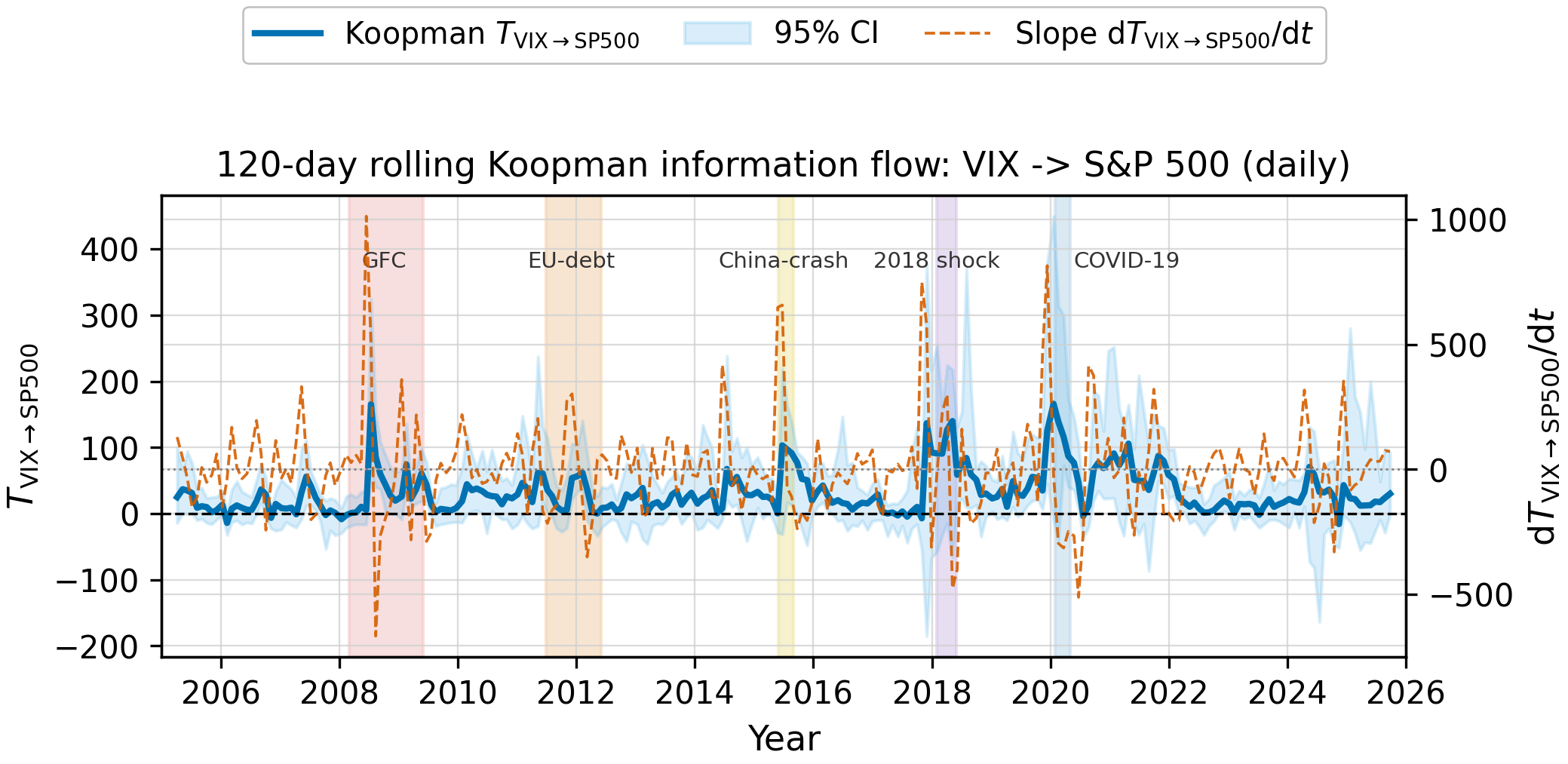}
    \caption{Rolling-window KNIF \(T_{\mathrm{VIX}\to \mathrm{SP}}\) on
    \emph{daily} data, 2005--2025, using a 120-trading-day window, with
    \(95\%\) bootstrap CI.  The dashed curve is the local slope
    \(\dd T_{\mathrm{VIX}\to \mathrm{SP}}/\dd t\).  Shaded regions mark five
    stress periods: GFC (pink, 2008--2009), EU-debt (orange, 2011--2012),
    China-crash (yellow, 2015), the 2018 volatility-and-trade-tension episode
    (purple, 2018), and COVID-19 (light blue, 2020).}
    \label{fig:mult_real_daily}
\end{figure*}

\paragraph{Result.}
VIX is constructed from S\&P~500 option prices~\cite{whaley2000investor}, and
the volatility-feedback literature expects information to flow from VIX to
subsequent S\&P~500 returns~\cite{bekaertwu2000,badshah2016}.  On daily data,
KNIF gives a positive \(T_{\mathrm{VIX}\to \mathrm{SP}}\), whereas the linear
estimator has the opposite sign in this windowed fit.  The sign separation reflects the fact that a
state-dependent-volatility channel enters KNIF through the second-order
generator term rather than only through a linear covariance closure.
Figure~\ref{fig:mult_real_daily} shows the daily 120-trading-day rolling-window
estimate.  The shaded regions mark five stress periods: the global financial
crisis of 2008--2009, the European sovereign-debt episode of 2011--2012, the
2015 China-crash period, the 2018 volatility-and-trade-tension episode, and the
COVID-19 shock in 2020.  Across these windows the estimated VIX-to-return flow
is predominantly positive, with the strongest responses during abrupt
volatility regimes.  A broad rise centered in spring 2018 aligns with the February
volatility shock and the subsequent U.S.--China trade-tension escalation around
the March 2018 Section 301 announcement and the April retaliation cycle.  Thus the estimator attributes more predictive content to volatility
when the market is stressed---the regime in which a multiplicative-noise channel
should be most visible.  We interpret this as an empirical consistency check
for the state-dependent-volatility mechanism, not as structural identification
of a particular option-pricing model.  Exact window, bootstrap, and ridge
settings are listed in Appendix~\ref{app:empirical_regularization}.

\section{Concluding Remarks}
\label{sec:conclusion}

This paper derives a source-frozen Koopman-generator identity for the Liang-Kleeman
information flow in sufficiently regular It\^o diffusions.  Starting from the
freeze operation in the entropy evolution, the derivation rewrites the
information-flow functional as a difference between the full target entropy
rate and its frozen counterpart.  The resulting formula keeps the exact
density-level Liang structure while making the source-frozen dependence
explicit.

On this basis, KNIF turns the source-frozen generator into a finite-dimensional
estimator: a tensor-product dictionary represents the projected Koopman
action, and the required target-conditioned source moments are estimated
directly from transition pairs.  The resulting pipeline is data-driven,
subspace-wise, and does not require reconstructing conditional densities.
Singleton subspaces recover component-wise flows, while grouped sources are
handled by the same projected formula.

Relative to the Causal Sensitivity Method of Pires et al.\cite{pires2024general}, the present construction is distinguished by two
features.  First, it is purely operator-based: the Koopman projection learns
the relevant frozen evolution directly from transition data instead of fitting
an explicit nonlinear drift-diffusion model.  Second, it is subspace-wise by
design, so the same estimator applies to scalar pairs and higher-dimensional
source-target blocks without changing the core algorithm.  Across S1--S3,
KNIF follows the reference curves in nonlinear-drift, multiplicative-noise,
and mixed regimes and achieves accuracy comparable to MF, with lower MAE in
three of the four reported cases; MF remains more accurate in the remaining
S1 case.  Together with the grouped-source synthetic example, these results
support KNIF as a unified data-driven framework for component-wise and
subspace-wise Liang information-flow estimation in finite-dimensional
nonlinear It\^o systems.

The method has been applied to a realistic financial market problem, the VIX/SP500 problem.  Using daily
return/volatility pairs and a rolling-window implementation, KNIF produces a
predominantly positive VIX-to-SP500 flow, with stronger responses during
stressed market periods.  This is consistent with the usual volatility-feedback
interpretation, whereas the linear additive-noise formula can give the opposite
sign.

The present estimator also has limitations that should be made explicit.  It is
a finite-dimensional, finite-dictionary approximation, so its accuracy and
computational cost depend on the choice and scaling of the dictionary, the
available data, and the regularization.  In particular, explicit tensor-product
dictionaries grow rapidly with both the number of subspaces and the size of each
local dictionary, and enlarging them can lead to poorly conditioned regressions.
Kernel-based EDMD offers a natural alternative by representing observables in a
reproducing-kernel Hilbert space rather than by an explicitly enumerated
dictionary~\cite{navarra2021,klus2020kernel}.  It does not, however, remove the
corresponding modeling choices, since the kernel and its parameters must still
be selected.  Sparse source-frozen projections, kernel methods, and learned
Koopman features are therefore natural directions for improving scalability.

There is also a separate statistical and spectral question concerning the
robustness of Koopman estimates from finite data, including the possibility of
spurious spectral features in EDMD-type approximations.  The present KNIF
implementation estimates projected generator blocks and contracts them with
conditional moments; it does not use a Koopman eigendecomposition in the
reported information-flow estimate.  Nevertheless, the stability of these
blocks and of the resulting flow under changes in data, dictionary, and
regularization requires systematic study.  Such robustness and spectral-
convergence analyses are beyond the scope of this paper.

\section*{Data Availability}

A reference implementation of KNIF and the code used to produce the
figures in this paper are available at
\url{https://github.com/BryanHuang66/KNIF}.
\appendix
\section{Proofs of the theorems in the main text}
\label{app:proofs}

\subsection{Proof of Theorem~\ref{thm:koopman_if}}
\label{app:proof_koopman_if}

We prove the Koopman representation of the Liang-Kleeman information flow in the
finite-dimensional Euclidean setting used in the main text.  The proof follows
the entropy-balance pipeline of Liang's freeze construction: compute the full
target entropy rate, compute the frozen target pseudo-entropy rate, subtract the
two rates so that the common full-system term cancels, and identify the
remainder with the source-frozen Koopman generator acting on the conditional
density.  The theorem states that, for the SDE
\[
    \dd \mathbf{x}_t=F(\mathbf{x}_t)\dd t+B(\mathbf{x}_t)\dd \mathbf{w}_t
\]
and for the source-frozen Koopman generator
\[
    \bigl({}^{\excl{\mathbf{x}_{\alpha_s}}}\!\cL\bigr)h
    =
    F_{\excl{\alpha_s}}\cdot\nabla_{\excl{\alpha_s}}h
    +
    \frac12
    G_{\excl{\alpha_s}\excl{\alpha_s}}
    :
    \nabla_{\excl{\alpha_s}}^2h,
\]
the information flow in the subspace framework of Liang (2022)\cite{liang2022} satisfies
\[
    T_{\alpha_s\to\alpha_r}(t)
    =
    \int_{\R^n}
        \rho_{\excl{\alpha_s}}(\mathbf{x}_{\excl{\alpha_s}},t)
        \bigl({}^{\excl{\mathbf{x}_{\alpha_s}}}\!\cL\bigr)
        \rho_{\alpha_s\mid\alpha_r}(\mathbf{x}_{\alpha_s}\mid\mathbf{x}_{\alpha_r},t)
    \dd \mathbf{x} .
\]

\begin{proof}
All densities in the proof are Lebesgue densities on the relevant Euclidean
coordinate spaces.  We work under the regularity convention stated in the
main text: the relevant marginal and conditional densities exist, the target
marginal is positive on the support being integrated over, the full and frozen
density evolutions are classical, entropy rates are finite, and the
integrations by parts below have no boundary contribution.  The diffusion
covariance \(G(\mathbf{x})=B(\mathbf{x})B(\mathbf{x})^\top\) is allowed to depend on the state; the
argument uses only the adjoint relation between the backward Kolmogorov
generator and the Fokker--Planck operator, which holds for general \(B(\mathbf{x})\).
The adjoint of the full Koopman generator is the Fokker--Planck operator
\[
    \cL^\ast \rho
    =
    -\nabla\cdot(F\rho)
    +
    \frac12\nabla^2:(G\rho),
\]
and the adjoint of the source-frozen Koopman generator is the same expression with
derivatives restricted to \(\mathbf{x}_{\excl{\alpha_s}}\):
\[
    \bigl({}^{\excl{\mathbf{x}_{\alpha_s}}}\!\cL\bigr)^\ast q
    =
    -\nabla_{\excl{\alpha_s}}\cdot(F_{\excl{\alpha_s}}q)
    +
    \frac12
    \nabla_{\excl{\alpha_s}}^2:
    (G_{\excl{\alpha_s}\excl{\alpha_s}}q).
\]
Inside this proof only, write
\[
    \beta=\{1,\ldots,n\}\setminus(\alpha_r\cup\alpha_s),
\]
so that \(\mathbf{x}\in\R^n\) is decomposed as
\((\mathbf{x}_{\alpha_r},\mathbf{x}_{\alpha_s},\mathbf{x}_\beta)\).  This temporary notation only makes
the marginalizations explicit; the subscript \(\beta\) is an index selection.
The leading symbol \({}^{\excl{\mathbf{x}_{\alpha_s}}}\!\) denotes the
freeze operation at the source value \(\mathbf{x}_{\alpha_s}\).  Frozen
comparison densities and pseudo-entropy are marked with a tilde.

\paragraph{Full entropy rate.}
The target entropy may be written in full-state form as
\begin{align}
    S_{\alpha_r}(t)
    &=
    -\int
        \rho_{\alpha_r}(\mathbf{x}_{\alpha_r},t)
        \log \rho_{\alpha_r}(\mathbf{x}_{\alpha_r},t)
    \dd \mathbf{x}_{\alpha_r}
    \notag\\
    &=
    -\int
        \rho(\mathbf{x},t)\log\rho_{\alpha_r}(\mathbf{x}_{\alpha_r},t)
    \dd \mathbf{x} .
    \label{eq:proof_target_entropy_full}
\end{align}
Differentiating Eq.~\eqref{eq:proof_target_entropy_full} along the full
system and using \(\partial_t\rho=\cL^\ast\rho\) gives
\begin{align}
    \frac{\dd S_{\alpha_r}(t)}{\dd t}
    &=
    -\int
        (\cL^\ast\rho)(\mathbf{x},t)
        \log\rho_{\alpha_r}(\mathbf{x}_{\alpha_r},t)
    \dd \mathbf{x}
    \notag\\
    &\quad
    -\int
        \rho(\mathbf{x},t)
        \frac{\partial_t\rho_{\alpha_r}(\mathbf{x}_{\alpha_r},t)}
             {\rho_{\alpha_r}(\mathbf{x}_{\alpha_r},t)}
    \dd \mathbf{x} .
    \label{eq:proof_full_entropy_derivative_raw}
\end{align}
The second integral vanishes after disintegrating over \(\mathbf{x}_{\alpha_r}\):
\begin{equation}
    \int
        \rho(\mathbf{x},t)
        \frac{\partial_t\rho_{\alpha_r}}
             {\rho_{\alpha_r}}
    \dd \mathbf{x}
    =
    \int
        \partial_t\rho_{\alpha_r}
    \dd \mathbf{x}_{\alpha_r}
    =
    0,
    \label{eq:proof_mass_cancellation}
\end{equation}
because the target marginal has unit mass.
Using the adjoint relation between \(\cL^\ast\) and \(\cL\), we obtain
\begin{equation}
    \left.
    \frac{\dd S_{\alpha_r}(t+\tau)}{\dd\tau}
    \right|_{\tau=0}
    =
    -\int
        \rho(\mathbf{x},t)\,
        \cL\log\rho_{\alpha_r}(\mathbf{x}_{\alpha_r},t)
    \dd \mathbf{x} .
    \label{eq:proof_full_entropy_rate}
\end{equation}

\paragraph{Frozen initial variation.}
The next step is to isolate the frozen contribution that distinguishes the
pseudo-entropy rate from the full entropy rate.  For fixed source
value \(\mathbf{x}_{\alpha_s}\), let
\[
    \widetilde{\rho}_{\excl{\alpha_s}}
    (\mathbf{x}_{\alpha_r},\mathbf{x}_\beta,\tau; \mathbf{x}_{\alpha_s})
\]
denote the density of the non-source variables under the
\(\alpha_s\)-frozen auxiliary dynamics.  The source coordinate
\(\mathbf{x}_{\alpha_s}\) is a parameter of this density, not a variable evolved by the
frozen dynamics.  This frozen density satisfies
\[
    \partial_\tau \widetilde{\rho}_{\excl{\alpha_s}}
    =
    \bigl({}^{\excl{\mathbf{x}_{\alpha_s}}}\!\cL\bigr)^\ast \widetilde{\rho}_{\excl{\alpha_s}}
\]
in the variables
\(\mathbf{x}_{\excl{\alpha_s}}=(\mathbf{x}_{\alpha_r},\mathbf{x}_\beta)\),
for each fixed value of \(\mathbf{x}_{\alpha_s}\).  Its target marginal is
\begin{equation}
    \widetilde{\rho}_{\alpha_r}
    (\mathbf{x}_{\alpha_r},\tau; \mathbf{x}_{\alpha_s})
    =
    \int
        \widetilde{\rho}_{\excl{\alpha_s}}
        (\mathbf{x}_{\alpha_r},\mathbf{x}_\beta,\tau; \mathbf{x}_{\alpha_s})
    \dd \mathbf{x}_\beta .
    \label{eq:proof_frozen_target_marginal}
\end{equation}
At the initial frozen time, the comparison is initialized from the non-source
marginal of the full ensemble:
\begin{align*}
    \widetilde{\rho}_{\excl{\alpha_s}}
    (\mathbf{x}_{\alpha_r},\mathbf{x}_\beta,0;\mathbf{x}_{\alpha_s})
    &=
    \rho_{\excl{\alpha_s}}(\mathbf{x}_{\alpha_r},\mathbf{x}_\beta,t),
    \\
    \widetilde{\rho}_{\alpha_r}
    (\mathbf{x}_{\alpha_r},0;\mathbf{x}_{\alpha_s})
    &=
    \rho_{\alpha_r}(\mathbf{x}_{\alpha_r},t).
\end{align*}
The first identity does not condition on \(\mathbf{x}_{\alpha_s}\).  It states that the
frozen comparison starts with the same law of the evolving coordinates
\(\mathbf{x}_{\excl{\alpha_s}}\) as the full ensemble.  The source value enters as a
parameter of the frozen coefficients and is averaged later in the full-state
integral.

Consider the term produced by differentiating the logarithmic frozen marginal
in the frozen pseudo-entropy functional:
\begin{align}
    J
    &=
    -\int
        \rho(\mathbf{x},t)
        \left.
        \frac{
            \partial_\tau
            \widetilde{\rho}_{\alpha_r}
            (\mathbf{x}_{\alpha_r},\tau;\mathbf{x}_{\alpha_s})
        }{
            \widetilde{\rho}_{\alpha_r}
            (\mathbf{x}_{\alpha_r},0;\mathbf{x}_{\alpha_s})
        }
        \right|_{\tau=0}
    \dd \mathbf{x} .
    \label{eq:proof_J_definition}
\end{align}
Using Eq.~\eqref{eq:proof_frozen_target_marginal}, define the frozen marginal
variation
\[
    H(\mathbf{x}_{\alpha_r},\mathbf{x}_{\alpha_s})
    =
    \int
        \left.
        \partial_\tau \widetilde{\rho}_{\excl{\alpha_s}}
        (\mathbf{x}_{\alpha_r},\mathbf{x}_\beta,\tau;\mathbf{x}_{\alpha_s})
        \right|_{\tau=0}
    \dd \mathbf{x}_\beta .
\]
Since
\[
\left.\partial_\tau\widetilde{\rho}_{\excl{\alpha_s}}\right|_{\tau=0}
=\bigl({}^{\excl{\mathbf{x}_{\alpha_s}}}\!\cL\bigr)^\ast
\rho_{\excl{\alpha_s}},
\]
this is the \(\mathbf{x}_\beta\)-marginal of the initial frozen Fokker--Planck
variation.
The compatible initialization and integration of the full density over
\(\mathbf{x}_\beta\) give
\begin{align*}
    J
    &=
    -\int
        \frac{\rho_{\alpha_r\alpha_s}}
             {\rho_{\alpha_r}}\,
        H
    \dd \mathbf{x}_{\alpha_r}\dd \mathbf{x}_{\alpha_s}
    \\
    &=
    -\int
        \rho_{\alpha_s\mid\alpha_r}
        \bigl({}^{\excl{\mathbf{x}_{\alpha_s}}}\!\cL\bigr)^\ast
        \rho_{\excl{\alpha_s}}
    \dd \mathbf{x} .
\end{align*}
Applying the frozen adjoint relation in the \(\mathbf{x}_{\excl{\alpha_s}}\)
variables for each fixed \(\mathbf{x}_{\alpha_s}\) gives
\begin{equation}
    J
    =
    -\int
        \rho_{\excl{\alpha_s}}(\mathbf{x}_{\excl{\alpha_s}},t)
        \bigl({}^{\excl{\mathbf{x}_{\alpha_s}}}\!\cL\bigr)
        \rho_{\alpha_s\mid\alpha_r}(\mathbf{x}_{\alpha_s}\mid\mathbf{x}_{\alpha_r},t)
    \dd \mathbf{x}
    .
    \label{eq:proof_frozen_variation}
\end{equation}
The boundary terms vanish under the classical density convention stated in
Sec.~\ref{subsec:frozen_generator}.  This is the finite-dimensional frozen
variation identity.  Notice how the two density factors arise:
\(\rho_{\excl{\alpha_s}}\) is the initial law of the evolving coordinates in
the frozen comparison, while
\(\rho_{\alpha_s\mid\alpha_r}\) comes from averaging the full density in the
outer entropy functional.

\paragraph{Frozen pseudo-entropy rate.}
With the frozen marginal variation established, we now derive the frozen target
pseudo-entropy rate.  Consider the frozen pseudo-entropy functional
\[
    \widetilde{S}_{\alpha_r}(t+\tau)
    =
    -\int
        \rho(\mathbf{x},t+\tau)
        \log
        \widetilde{\rho}_{\alpha_r}
        (\mathbf{x}_{\alpha_r},\tau;\mathbf{x}_{\alpha_s})
    \dd \mathbf{x} .
\]
Differentiating at \(\tau=0\) has two contributions.  The derivative of the
outer density \(\rho(\mathbf{x},t+\tau)\) is the same full-system contribution as in
Eq.~\eqref{eq:proof_full_entropy_rate}, because the logarithmic factor equals
\(\log\rho_{\alpha_r}\) at \(\tau=0\).  The derivative of the logarithmic
frozen marginal is exactly \(J\).  Therefore
\begin{align}
    \left.
    \frac{\dd\widetilde{S}_{\alpha_r}(t+\tau)}{\dd\tau}
    \right|_{\tau=0}
    &=
    -\int
        \rho(\mathbf{x},t)\,
        \cL\log\rho_{\alpha_r}(\mathbf{x}_{\alpha_r},t)
    \dd \mathbf{x}
    \notag\\
    &\quad
    -\int
        \rho_{\excl{\alpha_s}}(\mathbf{x}_{\excl{\alpha_s}},t)
        \bigl({}^{\excl{\mathbf{x}_{\alpha_s}}}\!\cL\bigr)
        \rho_{\alpha_s\mid\alpha_r}(\mathbf{x}_{\alpha_s}\mid\mathbf{x}_{\alpha_r},t)
    \dd \mathbf{x} .
    \label{eq:proof_frozen_pseudo_entropy_rate}
\end{align}
\paragraph{Cancellation.}
Finally, subtracting Eq.~\eqref{eq:proof_frozen_pseudo_entropy_rate} from
Eq.~\eqref{eq:proof_full_entropy_rate} cancels the common full-system term
and leaves the frozen contribution:
\[
    T_{\alpha_s\to\alpha_r}(t)
    =
    \int_{\R^n}
        \rho_{\excl{\alpha_s}}(\mathbf{x}_{\excl{\alpha_s}},t)
        \bigl({}^{\excl{\mathbf{x}_{\alpha_s}}}\!\cL\bigr)
        \rho_{\alpha_s\mid\alpha_r}(\mathbf{x}_{\alpha_s}\mid\mathbf{x}_{\alpha_r},t)
    \dd \mathbf{x} ,
\]
which is Eq.~\eqref{eq:koopman_if_full_state}.
\end{proof}

\subsection{Linear-Gaussian special case}
\label{app:linear_gaussian_recovery}

We verify that Eq.~\eqref{eq:koopman_if_full_state} reduces to the
linear-Gaussian trace formula of \cite{liang2008information} when
\(F(\mathbf{x})=A\mathbf{x}\), \(B\) is constant, and the ensemble law is Gaussian.  Write
\(\beta=\{1,\ldots,n\}\setminus(\alpha_r\cup\alpha_s)\).  Since
\(\rho_{\alpha_s\mid\alpha_r}\) depends only on
\((\mathbf{x}_{\alpha_r},\mathbf{x}_{\alpha_s})\), only the target-coordinate derivatives
survive in \(\bigl({}^{\excl{\mathbf{x}_{\alpha_s}}}\!\cL\bigr)\).  Thus
\begin{align*}
    \bigl({}^{\excl{\mathbf{x}_{\alpha_s}}}\!\cL\bigr)\rho_{\alpha_s\mid\alpha_r}
    &=
    \bigl(
        A_{\alpha_r\alpha_r}\mathbf{x}_{\alpha_r}
        +A_{\alpha_r\alpha_s}\mathbf{x}_{\alpha_s}
        +A_{\alpha_r\beta}\mathbf{x}_{\beta}
    \bigr)
    \cdot\nabla_{\alpha_r}\rho_{\alpha_s\mid\alpha_r}
    \\
    &\quad+
    \frac12
    G_{\alpha_r\alpha_r}
    :
    \nabla_{\alpha_r}^2\rho_{\alpha_s\mid\alpha_r}.
\end{align*}
The conditional density is Gaussian with mean
\[
    \mu_{\alpha_s\mid\alpha_r}(\mathbf{x}_{\alpha_r})
    =
    \mu_{\alpha_s}
    +
    \Sigma_{\alpha_s\alpha_r}
    \Sigma_{\alpha_r\alpha_r}^{-1}
    (\mathbf{x}_{\alpha_r}-\mu_{\alpha_r})
\]
and covariance \(\Sigma_{\alpha_s\mid\alpha_r}\).  Hence
\[
    \nabla_{\alpha_r}\log\rho_{\alpha_s\mid\alpha_r}
    =
    \Sigma_{\alpha_r\alpha_r}^{-1}
    \Sigma_{\alpha_r\alpha_s}
    \Sigma_{\alpha_s\mid\alpha_r}^{-1}
    \bigl(\mathbf{x}_{\alpha_s}-\mu_{\alpha_s\mid\alpha_r}(\mathbf{x}_{\alpha_r})\bigr).
\]
The terms involving \(A_{\alpha_r\alpha_r}\mathbf{x}_{\alpha_r}\) and
\(A_{\alpha_r\beta}\mathbf{x}_\beta\) are independent of \(\mathbf{x}_{\alpha_s}\), and hence
vanish after integrating
\(\nabla_{\alpha_r}\rho_{\alpha_s\mid\alpha_r}\) over \(\mathbf{x}_{\alpha_s}\).  The
remaining drift contribution to the information flow is therefore
\begin{align*}
    \E&\left[
        \bigl(A_{\alpha_r\alpha_s}\mathbf{x}_{\alpha_s}\bigr)^{\!\top}
        \Sigma_{\alpha_r\alpha_r}^{-1}
        \Sigma_{\alpha_r\alpha_s}
        \Sigma_{\alpha_s\mid\alpha_r}^{-1}
        \bigl(\mathbf{x}_{\alpha_s}-\mu_{\alpha_s\mid\alpha_r}(\mathbf{x}_{\alpha_r})\bigr)
    \right]
    \\
    &=
    \mathrm{Tr}\!\bigl(
        A_{\alpha_r\alpha_s}^{\top}
        \Sigma_{\alpha_r\alpha_r}^{-1}
        \Sigma_{\alpha_r\alpha_s}
    \bigr)
    =
    \mathrm{Tr}\!\bigl(
        A_{\alpha_r\alpha_s}
        \Sigma_{\alpha_s\alpha_r}
        \Sigma_{\alpha_r\alpha_r}^{-1}
    \bigr),
\end{align*}
where the first equality uses
\(\E[\,(\mathbf{x}_{\alpha_s}-\mu_{\alpha_s\mid\alpha_r})(\mathbf{x}_{\alpha_s}-\mu_{\alpha_s\mid\alpha_r})^{\top}\mid \mathbf{x}_{\alpha_r}\,]=\Sigma_{\alpha_s\mid\alpha_r}\).
The diffusion contribution vanishes because, for each \(\mathbf{x}_{\alpha_r}\),
\[
    \int\nabla_{\alpha_r}^2\rho_{\alpha_s\mid\alpha_r}(\mathbf{x}_{\alpha_s}\mid\mathbf{x}_{\alpha_r})
    \,\dd \mathbf{x}_{\alpha_s}
    =
    \nabla_{\alpha_r}^2\int\rho_{\alpha_s\mid\alpha_r}(\mathbf{x}_{\alpha_s}\mid\mathbf{x}_{\alpha_r})
    \,\dd \mathbf{x}_{\alpha_s}
    =0.
\]
Thus Eq.~\eqref{eq:koopman_if_full_state} evaluates to the trace formula
\[
    T_{\alpha_s\to\alpha_r}(t)
    =
    \mathrm{Tr}\!\bigl(
        A_{\alpha_r\alpha_s}
        \Sigma_{\alpha_s\alpha_r}
        \Sigma_{\alpha_r\alpha_r}^{-1}
    \bigr),
\]
recovering the linear-Gaussian additive-noise result in Liang (2022)\cite{liang2022}.

\section{Implementation Details}
\label{app:implementation}

\subsection{Dictionary choices}
\label{app:dictionary_choices}

The estimator uses a local dictionary for each subspace in the chosen
partition.  In the experiments these subspaces are single coordinates, and we
use either low-degree polynomial dictionaries or radial-basis dictionaries.  We
include a constant function in each local dictionary so that the tensor product
retains lower-order marginal features and so that target-only moment functions
can be embedded in the non-source product dictionary by using constant features
in the remaining blocks.

For polynomial dictionaries, the degree is kept small.  The purpose is not to
build a universal approximator, but to obtain a stable finite-dimensional
projection of the source-frozen Koopman operator.  For radial-basis dictionaries, centers are
placed over the empirical range of each coordinate in the panel sample.  All
features may be standardized before regression when the raw coordinates have
substantially different scales.

\subsection{From the information-flow formula to the weak-action readout}
\label{app:generator_regression}

This subsection derives the dictionary-projected KNIF estimator for an ordered
source--target pair \(\alpha_s\to\alpha_r\).  The population object is the
Koopman representation of information flow as established in Liang (2016)\cite{liang2016information}
\[
    T_{\alpha_s\to\alpha_r}(t)
    =
    \int
        \rho_{\excl{\alpha_s}}(\mathbf{x}_{\excl{\alpha_s}},t)
        \bigl({}^{\excl{\mathbf{x}_{\alpha_s}}}\!\cL\bigr)
        \rho_{\alpha_s\mid\alpha_r}(\mathbf{x}_{\alpha_s}\mid\mathbf{x}_{\alpha_r},t)
    \dd \mathbf{x} .
\]
Choose the source local dictionary
\[
    \phi^{(\alpha_s)}(\mathbf{x}_{\alpha_s})
    =
    \left(
        \phi^{(\alpha_s)}_0(\mathbf{x}_{\alpha_s}),\ldots,
        \phi^{(\alpha_s)}_{M_{\alpha_s}-1}(\mathbf{x}_{\alpha_s})
    \right)^\top
\]
and the non-source tensor-product dictionary
\[
    \Psi_{\excl{\alpha_s}}(\mathbf{x}_{\excl{\alpha_s}})
    =
    \bigotimes_{r\neq s}\phi^{(\alpha_r)}(\mathbf{x}_{\alpha_r}).
\]
Projecting the source-frozen generator onto the non-source dictionary gives a
matrix family \(K(\mathbf{x}_{\alpha_s})\).  We then expand
this finite-dimensional matrix family in the source dictionary:
\begin{equation}
    K(\mathbf{x}_{\alpha_s})
    \approx
    \sum_{\ell=0}^{M_{\alpha_s}-1}
    \phi^{(\alpha_s)}_\ell(\mathbf{x}_{\alpha_s})K_\ell^{(\alpha_s)},
    \label{eq:appendix_frozen_generator_expansion}
\end{equation}
where \(M_{\excl{\alpha_s}}=\prod_{r\neq s}M_{\alpha_r}\) is the non-source dictionary size.
Thus \(K_\ell^{(\alpha_s)}\in\R^{M_{\excl{\alpha_s}}\times M_{\excl{\alpha_s}}}\)
are coefficient blocks of the projected matrix family, not separately defined
continuous generator blocks.  The estimator contracts three ingredients:
the source-frozen Koopman blocks \(K_\ell^{(\alpha_s)}\), the
target-conditioned source moments
\(q_\ell^{(\alpha_s\to\alpha_r)}\), and the non-source feature mean
\(\mu_{\excl{\alpha_s}}\).

The source integral in the information-flow formula produces the
target-conditioned source expectations
\begin{equation}
    q_\ell^{(\alpha_s\to \alpha_r)}(\mathbf{x}_{\alpha_r})
    =
    \E[\,
        \phi^{(\alpha_s)}_\ell(\mathbf{x}_{\alpha_s})
        \mid \mathbf{x}_{\alpha_r}
    \,],
    \qquad
    \ell=0,\ldots,M_{\alpha_s}-1.
    \label{eq:appendix_q_definition}
\end{equation}
For the \(\ell\)-th source moment, embedding
\(q_\ell^{(\alpha_s\to\alpha_r)}\) as
\(\widetilde q_\ell^{(\alpha_s\to\alpha_r)}
\approx\Psi_{\excl{\alpha_s}}^\top c_\ell^{(\alpha_s,\alpha_r)}\)
gives the projected action
\begin{align*}
    &\left(c_\ell^{(\alpha_s,\alpha_r)}\right)^\top
    \bigl({}^{\excl{\mathbf{x}_{\alpha_s}}}\!\cL\bigr)
    \Psi_{\excl{\alpha_s}}(\mathbf{x}_{\excl{\alpha_s}})
    \\&\quad\approx
    \left(c_\ell^{(\alpha_s,\alpha_r)}\right)^\top
    K(\mathbf{x}_{\alpha_s})
    \Psi_{\excl{\alpha_s}}(\mathbf{x}_{\excl{\alpha_s}})
    \\&\quad=
    \sum_{m=0}^{M_{\alpha_s}-1}
    \phi^{(\alpha_s)}_m(\mathbf{x}_{\alpha_s})
    \left(c_\ell^{(\alpha_s,\alpha_r)}\right)^\top
    K_m^{(\alpha_s)}
    \Psi_{\excl{\alpha_s}}(\mathbf{x}_{\excl{\alpha_s}}).
\end{align*}
These functions depend only on the target subspace \(\alpha_r\).  In the next
subsection they are approximated and embedded into the non-source
dictionary as test vectors \(c_\ell^{(\alpha_s,\alpha_r)}\in\R^{M_{\excl{\alpha_s}}}\).  Once those
test vectors are available, define the non-source feature mean
\[
    \mu_{\excl{\alpha_s}}
    =
    \E[\Psi_{\excl{\alpha_s}}(\mathbf{x}_{\excl{\alpha_s}})].
\]
The resulting dictionary-projected population target is
\begin{equation}
    T_{\alpha_s\to\alpha_r}^D
    =
    \sum_{\ell=0}^{M_{\alpha_s}-1}
        \left(c_\ell^{(\alpha_s,\alpha_r)}\right)^\top
        K_\ell^{(\alpha_s)}
        \mu_{\excl{\alpha_s}}.
    \label{eq:appendix_projected_target}
\end{equation}
This is the population object approximated by the estimator.

To connect Eq.~\eqref{eq:appendix_projected_target} with the actual weak-action
implementation, define
\[
    \tau_\ell^{(\alpha_s,\alpha_r)}
    :=
    \left(c_\ell^{(\alpha_s,\alpha_r)}\right)^\top
    K_\ell^{(\alpha_s)}
    \mu_{\excl{\alpha_s}},
    \qquad
    T_{\alpha_s\to\alpha_r}^D
    =
    \sum_{\ell=0}^{M_{\alpha_s}-1}\tau_\ell^{(\alpha_s,\alpha_r)}.
\]
The weak-action algorithm recovers these scalars \(\tau_\ell^{(\alpha_s,\alpha_r)}\) without
materializing the full matrices \(K_\ell^{(\alpha_s)}\).  The construction has three
steps:
\begin{enumerate}
    \item estimate the target-conditioned source expectations
    \(q_\ell^{(\alpha_s\to \alpha_r)}\);
    \item embed them as non-source test vectors \(c_\ell^{(\alpha_s,\alpha_r)}\);
    \item read out the scalars \(\tau_\ell^{(\alpha_s,\alpha_r)}\) through a source-wise
    weak-action regression and sum them.
\end{enumerate}
The rest of this appendix follows exactly this order.

\subsection{Computing target-conditioned source expectations}
\label{app:moment_conditioning}

Equation~\eqref{eq:appendix_q_definition} defines the functions that must be
estimated from data.  We approximate each one in the target local dictionary:
\begin{equation}
    q_\ell^{(\alpha_s\to \alpha_r)}(\mathbf{x}_{\alpha_r})
    \approx
    \phi^{(\alpha_r)}(\mathbf{x}_{\alpha_r})^\top\theta_\ell^{(\alpha_s,\alpha_r)}.
    \label{eq:appendix_q_projection}
\end{equation}
The coefficient vector \(\theta_\ell^{(\alpha_s,\alpha_r)}\in\R^{M_{\alpha_r}}\) is the population
least-squares coefficient for regressing
\(\phi^{(\alpha_s)}_\ell(\mathbf{x}_{\alpha_s})\) onto the target feature vector
\(\phi^{(\alpha_r)}(\mathbf{x}_{\alpha_r})\).  The corresponding population Gram matrix is
\[
    H_{\alpha_r}
    =
    \E[\phi^{(\alpha_r)}(\mathbf{x}_{\alpha_r})\phi^{(\alpha_r)}(\mathbf{x}_{\alpha_r})^\top].
\]

Now consider the observed transition origins
\[
    X_0,\ldots,X_{N-1},
\]
and define the target local feature matrix
\[
    \Phi_{\alpha_r}
    =
    \begin{bmatrix}
        \phi^{(\alpha_r)}((X_0)_{\alpha_r})^\top\\
        \vdots\\
        \phi^{(\alpha_r)}((X_{N-1})_{\alpha_r})^\top
    \end{bmatrix}
    \in\R^{N\times M_{\alpha_r}}.
\]
Define the source local feature matrix separately as
\[
    \Phi_{\alpha_s}
    =
    \begin{bmatrix}
        \phi^{(\alpha_s)}((X_0)_{\alpha_s})^\top\\
        \vdots\\
        \phi^{(\alpha_s)}((X_{N-1})_{\alpha_s})^\top
    \end{bmatrix}
    \in\R^{N\times M_{\alpha_s}}.
\]
The empirical Gram matrix is
\[
    \widehat H_{\alpha_r}
    =
    \frac1N\Phi_{\alpha_r}^\top\Phi_{\alpha_r}.
\]
The coefficients are estimated columnwise by ridge regression, or
simultaneously in matrix form by
\begin{equation}
    \widehat\Theta^{(\alpha_s,\alpha_r)}
    =
    \left(
        \frac1N\Phi_{\alpha_r}^\top\Phi_{\alpha_r}+\lambda_M I
    \right)^{-1}
    \left(
        \frac1N\Phi_{\alpha_r}^\top\Phi_{\alpha_s}
    \right),
    \label{eq:empirical_qell_regression}
\end{equation}
where the \(\ell\)-th column
\(\widehat\theta_\ell^{(\alpha_s,\alpha_r)}\in\R^{M_{\alpha_s}}\) estimates
\(\theta_\ell^{(\alpha_s,\alpha_r)}\).  Large condition numbers of
\(\widehat H_{\alpha_r}+\lambda_M I\) indicate that the target dictionary is too
redundant for the available sample size.

The next step is to convert the target-only coefficient
\(\theta_\ell^{(\alpha_s,\alpha_r)}\) into a coefficient vector in the full non-source
product dictionary.  Let
\[
    \beta_1,\ldots,\beta_{p-1}
\]
be the ordered list of non-source blocks, so that
\[
    \Psi_{\excl{\alpha_s}}
    =
    \phi^{(\beta_1)}
    \otimes\cdots\otimes
    \phi^{(\beta_{p-1})}.
\]
Assume the target block is the \(m\)-th non-source block, that is,
\(\beta_m=\alpha_r\).  For each non-target non-source block \(\beta_j\), let
\[
    e_0^{(\beta_j)}\in\R^{M_{\beta_j}}
\]
denote the coordinate vector that selects the constant basis function
\(\phi^{(\beta_j)}_0\equiv 1\).  Then the population test vector is
\begin{equation}
    c_\ell^{(\alpha_s,\alpha_r)}
    =
    e_0^{(\beta_1)}
    \otimes\cdots\otimes
    e_0^{(\beta_{m-1})}
    \otimes
        \theta_\ell^{(\alpha_s,\alpha_r)}
    \otimes
    e_0^{(\beta_{m+1})}
    \otimes\cdots\otimes
    e_0^{(\beta_{p-1})}.
    \label{eq:embedding_explicit}
\end{equation}
By construction,
\begin{equation}
    \Psi_{\excl{\alpha_s}}(\mathbf{x}_{\excl{\alpha_s}})^\top
    c_\ell^{(\alpha_s,\alpha_r)}
    \approx
    q_\ell^{(\alpha_s\to \alpha_r)}(\mathbf{x}_{\alpha_r}),
    \label{eq:appendix_c_embedding}
\end{equation}
with no dependence on the remaining non-source coordinates.  The empirical test
vector \(\widehat c_\ell^{(\alpha_s,\alpha_r)}\) is obtained from the same tensor embedding
after replacing \(\theta_\ell^{(\alpha_s,\alpha_r)}\) by \(\widehat\theta_\ell^{(\alpha_s,\alpha_r)}\).

\subsection{Source-wise weak-action assembly}
\label{app:code_level_assembly}

After the test vectors have been defined, the remaining task is to recover the
scalars \(\tau_\ell^{(\alpha_s,\alpha_r)}\) in Eq.~\eqref{eq:appendix_projected_target}
without constructing the matrices \(K_\ell^{(\alpha_s)}\) explicitly.  This is the
purpose of the weak-action regression.

Consider the observed transition pairs
\[
    (X_0,X_0^+),\ldots,(X_{N-1},X_{N-1}^+).
\]
For a fixed source block \(\alpha_s\), define the non-source feature vector at
the transition origin by
\[
    \Phi_{0,k,\excl{\alpha_s}}
    :=
    \Psi_{\excl{\alpha_s}}((X_k)_{\excl{\alpha_s}})
    \in\R^{M_{\excl{\alpha_s}}},
\]
and the non-source feature vector at the transition successor by
\[
    \Phi_{1,k,\excl{\alpha_s}}
    :=
    \Psi_{\excl{\alpha_s}}((X_k^+)_{\excl{\alpha_s}})
    \in\R^{M_{\excl{\alpha_s}}}.
\]
The finite-difference feature response is then defined as
\begin{equation}
    Y_{k,\excl{\alpha_s}}
    :=
    \frac{\Phi_{1,k,\excl{\alpha_s}}-\Phi_{0,k,\excl{\alpha_s}}}{\Delta t}
    \in\R^{M_{\excl{\alpha_s}}}.
    \label{eq:appendix_Y_definition}
\end{equation}
This is the empirical analogue of the generator action on the non-source
dictionary.

Next define the empirical non-source feature mean
\begin{equation}
    \widehat\mu_{\excl{\alpha_s}}
    :=
    \frac1N\sum_{k=0}^{N-1}\Phi_{0,k,\excl{\alpha_s}},
    \label{eq:appendix_mu_hat_definition}
\end{equation}
and the centered non-source feature vector
\begin{equation}
    \widetilde\Phi_{k,\excl{\alpha_s}}
    :=
    \Phi_{0,k,\excl{\alpha_s}}-\widehat\mu_{\excl{\alpha_s}}.
    \label{eq:appendix_centered_feature_definition}
\end{equation}

Now fix an arbitrary test vector \(c\in\R^{M_{\excl{\alpha_s}}}\).  It defines the
non-source observable
\[
    g_c(\mathbf{x}_{\excl{\alpha_s}})
    :=
    c^\top\Psi_{\excl{\alpha_s}}(\mathbf{x}_{\excl{\alpha_s}}).
\]
At the transition origin and successor, this observable takes the values
\[
    g_c((X_k)_{\excl{\alpha_s}})
    =
    c^\top\Phi_{0,k,\excl{\alpha_s}},
    \qquad
    g_c((X_k^+)_{\excl{\alpha_s}})
    =
    c^\top\Phi_{1,k,\excl{\alpha_s}}.
\]
Therefore its finite-difference response along the \(k\)-th transition is
\[
    \frac{
        g_c((X_k^+)_{\excl{\alpha_s}})
        -
        g_c((X_k)_{\excl{\alpha_s}})
    }{\Delta t}
    =
    c^\top
    \frac{
        \Phi_{1,k,\excl{\alpha_s}}-\Phi_{0,k,\excl{\alpha_s}}
    }{\Delta t}
    =
    c^\top Y_{k,\excl{\alpha_s}}.
\]
This scalar is the weak response attached to the test vector \(c\):
\begin{equation}
    d_c(k)
    :=
    c^\top Y_{k,\excl{\alpha_s}}.
    \label{eq:weak_action_response}
\end{equation}
Next connect this observable-level response with the projected source-frozen
Koopman generator.  Equation~\eqref{eq:appendix_frozen_generator_expansion} gives
\[
    K(\mathbf{x}_{\alpha_s})
    \Psi_{\excl{\alpha_s}}(\mathbf{x}_{\excl{\alpha_s}})
    \approx
    \sum_{a=0}^{M_{\alpha_s}-1}
    \phi^{(\alpha_s)}_a(\mathbf{x}_{\alpha_s})
    K_a^{(\alpha_s)}
    \Psi_{\excl{\alpha_s}}(\mathbf{x}_{\excl{\alpha_s}}).
\]
Applying the linear functional \(c^\top\) to both sides yields the
dictionary-projected generator action on \(g_c\):
\[
    \bigl({}^{\excl{\mathbf{x}_{\alpha_s}}}\!\cL\bigr)g_c
    \approx
    \sum_{a=0}^{M_{\alpha_s}-1}
    \phi^{(\alpha_s)}_a(\mathbf{x}_{\alpha_s})
    c^\top K_a^{(\alpha_s)}
    \Psi_{\excl{\alpha_s}}(\mathbf{x}_{\excl{\alpha_s}}).
\]
Evaluating this expression at the transition origins \(X_k\), and then
splitting the non-source feature vector into mean plus centered fluctuation,
\[
    \Phi_{0,k,\excl{\alpha_s}}
    =
    \mu_{\excl{\alpha_s}}
    +
    \bigl(\Phi_{0,k,\excl{\alpha_s}}-\mu_{\excl{\alpha_s}}\bigr),
\]
gives
\begin{align}
    d_c(k)
    &\approx
    \sum_{a=0}^{M_{\alpha_s}-1}
        \phi^{(\alpha_s)}_a((X_k)_{\alpha_s})
        c^\top K_a^{(\alpha_s)}\mu_{\excl{\alpha_s}}
    \notag\\
    &\quad+
    \sum_{a=0}^{M_{\alpha_s}-1}
        \phi^{(\alpha_s)}_a((X_k)_{\alpha_s})
        c^\top K_a^{(\alpha_s)}
        \bigl(\Phi_{0,k,\excl{\alpha_s}}-\mu_{\excl{\alpha_s}}\bigr).
    \label{eq:weak_action_decomposition}
\end{align}
This is the key weak-action identity.  The first line contains exactly the
scalar contractions needed in Eq.~\eqref{eq:appendix_projected_target}.  The
second line is a centered fluctuation term that must be controlled in the
regression.

Motivated by the first line of Eq.~\eqref{eq:weak_action_decomposition}, define
the population action coefficient
\begin{equation}
    \gamma_a(c)
    :=
    c^\top K_a^{(\alpha_s)}\mu_{\excl{\alpha_s}}.
    \label{eq:weak_action_gamma_target}
\end{equation}
When \(c=c_\ell^{(\alpha_s,\alpha_r)}\), this gives
\[
    \gamma_\ell(c_\ell^{(\alpha_s,\alpha_r)})
    =
    \left(c_\ell^{(\alpha_s,\alpha_r)}\right)^\top
    K_\ell^{(\alpha_s)}
    \mu_{\excl{\alpha_s}}
    =
    \tau_\ell^{(\alpha_s,\alpha_r)}.
\]
Therefore
\begin{equation}
    T_{\alpha_s\to\alpha_r}^D
    =
    \sum_{\ell=0}^{M_{\alpha_s}-1}
    \gamma_\ell(c_\ell^{(\alpha_s,\alpha_r)}).
    \label{eq:appendix_projected_to_gamma}
\end{equation}
This equation is the precise bridge from the projected target to the weak-action
readout.

To estimate \(\gamma_a(c)\) from data, the regression uses two source-wise
blocks.  The first is the action block, containing the source features
\[
    \phi^{(\alpha_s)}_a((X_k)_{\alpha_s}),
    \qquad a=0,\ldots,M_{\alpha_s}-1.
\]
The second is the control block, containing the products
\[
    \phi^{(\alpha_s)}_a((X_k)_{\alpha_s})
    \widetilde\Phi_{k,\excl{\alpha_s}},
    \qquad a=0,\ldots,M_{\alpha_s}-1.
\]
For one fixed test vector \(c\), the weak-action regression model is
\begin{align}
    d_c(k)
    &\approx
    \sum_{a=0}^{M_{\alpha_s}-1}
        \phi^{(\alpha_s)}_a((X_k)_{\alpha_s})\gamma_a(c)
    \notag\\
    &\quad+
    \sum_{a=0}^{M_{\alpha_s}-1}
        \phi^{(\alpha_s)}_a((X_k)_{\alpha_s})
        \eta_a(c)^\top
        \widetilde\Phi_{k,\excl{\alpha_s}},
    \label{eq:weak_action_model}
\end{align}
where \(\eta_a(c)\in\R^{M_{\excl{\alpha_s}}}\) is the coefficient vector associated
with the centered fluctuation term.  The empirical ridge problem for this
column is
\begin{align}
    \min_{\gamma,\eta}\quad
    &\frac1N\sum_{k=0}^{N-1}
    \Bigl[
        d_c(k)
        -
        \sum_{a=0}^{M_{\alpha_s}-1}
        \phi^{(\alpha_s)}_a((X_k)_{\alpha_s})\gamma_a
        \notag\\
        &\hspace{4em}
        -
        \sum_{a=0}^{M_{\alpha_s}-1}
        \phi^{(\alpha_s)}_a((X_k)_{\alpha_s})
        \eta_a^\top\widetilde\Phi_{k,\excl{\alpha_s}}
    \Bigr]^2
    \notag\\
    &\hspace{4em}+
    \lambda_A\|\gamma_{\mathrm{nc}}\|_2^2
    +
    \lambda_N\sum_{a=0}^{M_{\alpha_s}-1}\|\eta_a\|_2^2 .
    \label{eq:weak_action_ridge}
\end{align}
Here \(\gamma_{\mathrm{nc}}\) denotes the non-constant source-action
coefficients, that is, all entries of \(\gamma\) except the one attached to the
constant source basis function \(\phi^{(\alpha_s)}_0\equiv1\).  The implementation
leaves that constant-source coefficient unpenalized.

For a fixed source \(\alpha_s\), the same source-wise design matrix is reused
for all targets with \(r\neq s\).  For each target index, the response
columns are
\[
    d_{\widehat c_\ell^{(\alpha_s,\alpha_r)}}(k)
    =
    (\widehat c_\ell^{(\alpha_s,\alpha_r)})^\top Y_{k,\excl{\alpha_s}},
    \qquad
    \ell=0,\ldots,M_{\alpha_s}-1.
\]
The final weak-action estimator is obtained by replacing
\(c_\ell^{(\alpha_s,\alpha_r)}\) and \(\gamma_\ell(c_\ell^{(\alpha_s,\alpha_r)})\) in
Eq.~\eqref{eq:appendix_projected_to_gamma} by their empirical counterparts:
\begin{equation}
    \widehat T_{\alpha_s\to\alpha_r}^{\mathrm{weak}}
    =
    \sum_{\ell=0}^{M_{\alpha_s}-1}
    \widehat\gamma_\ell
    \left(\widehat c_\ell^{(\alpha_s,\alpha_r)}\right).
    \label{eq:appendix_weak_estimator}
\end{equation}
In the correctly specified, unregularized population limit,
\(\widehat T_{\alpha_s\to\alpha_r}^{\mathrm{weak}}\) converges to
\(T_{\alpha_s\to\alpha_r}^D\).

\begin{algorithm}[H]
\caption{Source-wise weak-action KNIF}
\label{alg:weak_action_knif}
\begin{algorithmic}[1]
\Require Transition pairs \((X_k,X_k^+)\); partition
\(\{\alpha_1,\ldots,\alpha_p\}\); dictionaries \(\phi^{(\alpha_r)}\); ridge
penalties \(\lambda_M,\lambda_A,\lambda_N\); interval \(\Delta t\).
\For{each source subspace \(\alpha_s\)}
    \State For every transition \(k\), form
    \(\Phi_{0,k,\excl{\alpha_s}}
    =\Psi_{\excl{\alpha_s}}((X_k)_{\excl{\alpha_s}})\) and
    \(\Phi_{1,k,\excl{\alpha_s}}
    =\Psi_{\excl{\alpha_s}}((X_k^+)_{\excl{\alpha_s}})\).
    \State Form the finite-difference response
    \(Y_{k,\excl{\alpha_s}}
    =(\Phi_{1,k,\excl{\alpha_s}}-\Phi_{0,k,\excl{\alpha_s}})/\Delta t\).
    \State Form the empirical mean
    \(\widehat\mu_{\excl{\alpha_s}}
    =N^{-1}\sum_{k=0}^{N-1}\Phi_{0,k,\excl{\alpha_s}}\) and the centered
    features \(\widetilde\Phi_{k,\excl{\alpha_s}}
    =\Phi_{0,k,\excl{\alpha_s}}-\widehat\mu_{\excl{\alpha_s}}\).
    \For{each target subspace index \(r\neq s\)}
        \State Estimate the target-conditioned source expectations by
        Eq.~\eqref{eq:empirical_qell_regression}.
        \State Embed the moment coefficients into non-source test vectors
        \(\widehat c_\ell^{(\alpha_s,\alpha_r)}\).
        \State Form weak responses
        \(d_{\widehat c_\ell^{(\alpha_s,\alpha_r)}}(k)
        =(\widehat c_\ell^{(\alpha_s,\alpha_r)})^\top Y_{k,\excl{\alpha_s}}\).
    \EndFor
    \State Stack all weak responses and solve the multi-output version of
    Eq.~\eqref{eq:weak_action_ridge}, leaving the constant source-action
    coefficient unpenalized.
    \For{each target subspace index \(r\neq s\)}
        \State Set
        \(
            \widehat T_{\alpha_s\to\alpha_r}
            =
            \sum_{\ell=0}^{M_{\alpha_s}-1}
            \widehat\gamma_\ell(\widehat c_\ell^{(\alpha_s,\alpha_r)})
        \).
    \EndFor
\EndFor
\Ensure Matrix \(\widehat T\) with
\(\widehat T[\alpha_r,\alpha_s]=\widehat T_{\alpha_s\to\alpha_r}\).
\end{algorithmic}
\end{algorithm}

\subsection{Uncertainty diagnostics}
\label{app:uncertainty_diagnostics}

For the panel regime, a bootstrap over independent transition pairs or
independent panel units estimates sampling variability of the estimated flow
entries.
Large flows should be interpreted together with these bootstrap diagnostics and
with the generator \(R^2\) values.

\subsection{Tensor-product scaling}
\label{app:tensor_scaling}

If the local dictionary sizes are \(M_{\alpha_1},\ldots,M_{\alpha_p}\), the full product
dictionary has size
\[
    M_{\mathrm{full}}=\prod_{r=1}^p M_{\alpha_r} .
\]
Learning the complete projected generator therefore scales poorly with the
number of segments.  A direct source-specific frozen family on
\(\Psi_{\excl{\alpha_s}}\) already avoids fitting the full-state generator, but
it still stores \(M_{\alpha_s}(M_{\excl{\alpha_s}})^2\) block entries, where
\(M_{\excl{\alpha_s}}=\prod_{q\neq s}M_{\alpha_q}\).  The weak-action implementation reduces
the fitted design dimension for a fixed source to
\[
    M_{\alpha_s}+M_{\alpha_s}M_{\excl{\alpha_s}},
\]
and reuses this source-wise design for all targets.  The method is intended for
low-dimensional and moderately dimensional nonlinear systems where the product
dictionary is still controlled.  High-dimensional neural or language-model
applications would require different basis constructions and are outside the
scope of this paper.

\section{Additional Experimental Details}
\label{app:empirical_details}

\subsection{Regularization Used in the Reported Experiments}
\label{app:empirical_regularization}

The reported KNIF experiments use the weak-action implementation of
Appendix~\ref{app:implementation}.  Three ridge parameters appear in the
code-level estimator: \(\lambda_M\) for the target-conditioned source-moment
regression, \(\lambda_A\) for the source-action coefficients \(\gamma\), and
\(\lambda_N\) for the centered nuisance coefficients \(\eta\).
These parameters are numerical stabilizers rather than part of the information flow itself.  In the experiments we keep them fixed
within each benchmark family.

\paragraph{The stochastic potential system benchmark.}
The singleton curves in Fig.~\ref{fig:pires_total_accuracy} use the
degree-two product polynomial KNIF configuration
\(
(\lambda_M,\lambda_A,\lambda_N)=(10^{-8},10^{-6},10^{-6})
\)
for all three scenarios S1--S3.  The grouped-source convergence check in
Fig.~\ref{fig:subspace_product_convergence} uses a separate grouped-source
dictionary with
\(
(\lambda_M,\lambda_A,\lambda_N)=(10^{-8},10^{-7},10^{-7})
\).
For the stochastic gradient model reference methods, CSM uses degree-six conditional-moment
regression on the reference sample and degree-four conditional-moment
regression on the evaluation sample; the polynomial conditional-moment fits use
an intercept-unpenalized ridge of size \(10^{-10}\).  The MF baseline fits the
drift and diffusion regressions on a model-aligned monomial class using the
same intercept-unpenalized ridge \(10^{-10}\).  The ML baseline is ordinary
least squares without an additional ridge term.

\paragraph{Additional synthetic checks.}
The polynomial controlled benchmark used for the signal-versus-null
validation adopts
\(
(\lambda_M,\lambda_A,\lambda_N)=(10^{-5},10^{-4},10^{-2})
\),
which is also the default setting in the Boltzmann synthetic benchmark.  This
same order of magnitude is used in the broader nonlinear benchmark sweeps when
the dictionary size remains moderate.  The stronger nuisance penalty reflects
the higher dimension of the centered interaction block in the weak-action
regression.

\paragraph{Dictionary-sensitivity sweeps.}
For the S3 polynomial-potential sweep, the polynomial, Legendre, and
Chebyshev dictionaries use the default  setting
\(
(\lambda_M,\lambda_A,\lambda_N)=(10^{-8},10^{-6},10^{-6})
\).
The mixed polynomial-plus-Fourier dictionary uses
\(
(\lambda_M,\lambda_A,\lambda_N)=(10^{-5},10^{-5},10^{2})
\),
while the pure Fourier and random-Fourier dictionaries use
\(
(\lambda_M,\lambda_A,\lambda_N)=(10^{-6},10^{-5},10^{-5})
\).
For the trigonometric benchmark, the polynomial, Legendre, and Chebyshev
methods again use the default setting, the mixed
polynomial-plus-Fourier dictionary uses
\(
(\lambda_M,\lambda_A,\lambda_N)=(10^{-5},10^{-5},10^{1})
\),
the Fourier and random-Fourier dictionaries use
\(
(\lambda_M,\lambda_A,\lambda_N)=(10^{-6},10^{-5},10^{-5})
\),
and the higher-sample Fourier reference uses
\(
(\lambda_M,\lambda_A,\lambda_N)=(10^{-7},10^{-6},10^{-6})
\).

\paragraph{Real-data rolling windows.}
The daily VIX/S\&P~500 figure in Fig.~\ref{fig:mult_real_daily} uses a degree-two
polynomial dictionary with
\(
(\lambda_M,\lambda_A,\lambda_N)=(10^{-2},10^{-2},10^{-1})
\)
in every rolling window and bootstrap resample.  The plotted series uses a
120-trading-day rolling window, 20-trading-day step size, 40 bootstrap
resamples per window, and a minimum of 90 transition pairs retained for each
windowed fit.  The linear reference of Liang\cite{Liang2014,liang2022} is computed from the same windowed
transition pairs by least squares, with only the covariance regularized by a
tiny diagonal term when needed for inversion.

\subsection{Dictionary Sensitivity in the S3 Benchmark}

\begin{figure}[t]
    \centering
    \includegraphics[width=0.95\columnwidth]{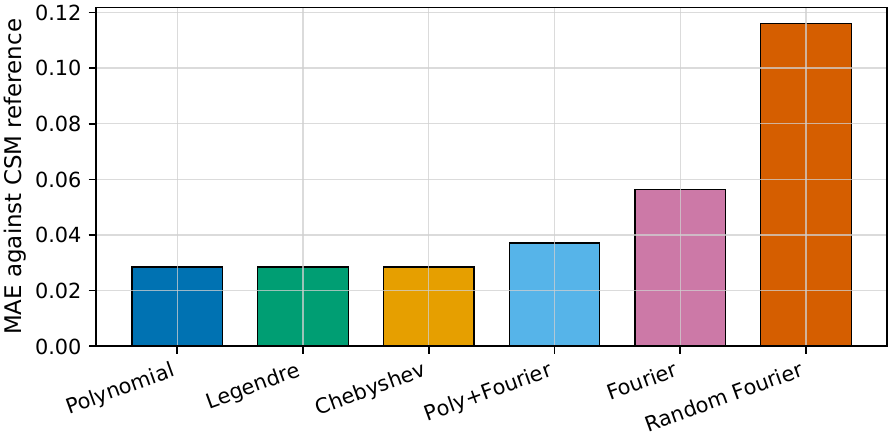}
    \caption{Dictionary sensitivity on the S3 mixed nonlinear
    drift/state-dependent-diffusion benchmark.  Errors are MAE values against
    the CSM reference, averaged over the three reported directed edges and the
    S3 parameter grid.}
    \label{fig:s3_dictionary_sweep}
\end{figure}

Because KNIF is a projected estimator, the dictionary is a numerical modeling
choice.  We repeat the S3 mixed nonlinear drift/state-dependent-diffusion
setting with degree-two polynomial, Legendre, Chebyshev, Fourier, random
Fourier, and polynomial-plus-Fourier dictionaries.
Figure~\ref{fig:s3_dictionary_sweep} reports MAE against the CSM reference,
averaged over three directed edges and the S3 parameter grid.  Polynomial,
Legendre, and Chebyshev bases are nearly indistinguishable on this polynomial
potential model.  The polynomial-plus-Fourier dictionary uses one Fourier
harmonic and a stronger nuisance ridge in the weak-action regression; it does
not materially improve this case, while purely Fourier-based features are less
aligned with the drift/diffusion structure.

\subsection{Dictionary Sensitivity in a Trigonometric Benchmark}

\begin{figure}[t]
    \centering
    \includegraphics[width=0.95\columnwidth]{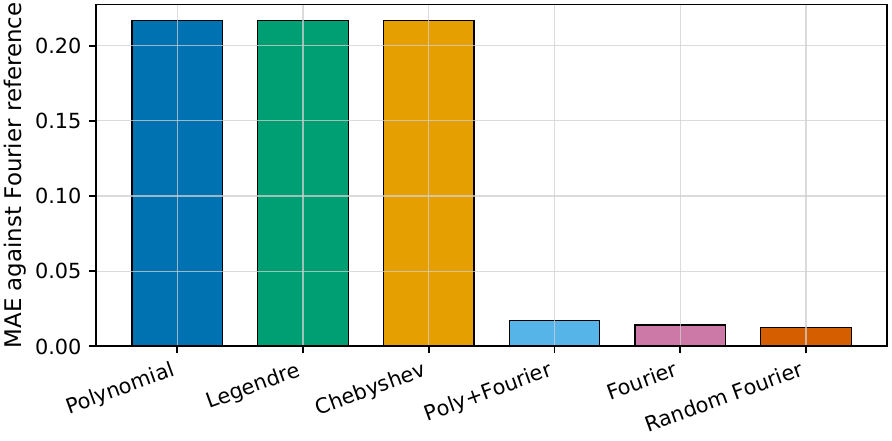}
    \caption{Dictionary sensitivity in a trigonometric source-to-target
    benchmark.  Errors are MAE values against a high-sample Fourier reference,
    averaged over three coupling strengths.}
    \label{fig:trig_dictionary_sweep}
\end{figure}

To complement the polynomial-potential S3 benchmark, we also use a stable
two-dimensional stochastic system with trigonometric source-to-target drift,
\[
    \begin{aligned}
    \dd x_t
        &= -x_t\dd t+\sqrt{2}\dd w_{1,t},\\
    \dd y_t
        &= \{-0.8y_t+\beta\sin(2x_t)+0.25\cos(x_t)\}\dd t
           +0.6\dd w_{2,t}.
    \end{aligned}
\]
The reference is a higher-sample KNIF estimate with a richer Fourier
dictionary.  Figure~\ref{fig:trig_dictionary_sweep} reports the MAE averaged
over \(\beta\in\{0.5,1.0,1.5\}\).  Fourier features and the
polynomial-plus-Fourier dictionary are better aligned with the trigonometric
coupling than purely low-degree polynomial bases, illustrating why the
dictionary should be treated as part of the numerical model.

\bibliography{references}

@article{liang2005information,
  title = {Information Transfer between Dynamical System Components},
  author = {Liang, X. San and Kleeman, Richard},
  journal = {Physical Review Letters},
  volume = {95},
  number = {24},
  pages = {244101},
  year = {2005},
  doi = {10.1103/PhysRevLett.95.244101}
}

@Book{Pearl2009,
author = {Pearl, Judea}, 
title = {Causality. Models, Reasoning, and Inference}, 
pages = {5359}, 
publisher = {Cambridge University Press}, 
year = {2009}, }

@article{liang2008information,
  title = {Information Flow within Stochastic Dynamical Systems},
  author = {Liang, X. San},
  journal = {Physical Review E},
  volume = {78},
  number = {3},
  pages = {031113},
  year = {2008},
  doi = {10.1103/PhysRevE.78.031113}
}

@article{liang2016information,
  title = {Information flow and causality as rigorous notions ab initio},
  author = {Liang, X. San},
  journal = {Physical Review E},
  volume = {94},
  number = {5},
  pages = {052201},
  year = {2016},
  publisher = {American Physical Society},
  doi = {10.1103/PhysRevE.94.052201}
}

@article{pires2024general,
  title = {A General Theory to Estimate Information Transfer in Nonlinear Systems},
  author = {Pires, Carlos A. and Docquier, David and Vannitsem, St{\'e}phane},
  journal = {Physica D: Nonlinear Phenomena},
  volume = {458},
  pages = {133988},
  year = {2024},
  doi = {10.1016/j.physd.2023.133988}
}

@article{williams2015data,
  title = {A data-driven approximation of the Koopman operator: Extending dynamic mode decomposition},
  author = {Williams, Matthew O. and Kevrekidis, Ioannis G. and Rowley, Clarence W.},
  journal = {Journal of Nonlinear Science},
  volume = {25},
  pages = {1307--1346},
  year = {2015},
  doi = {10.1007/s00332-015-9258-5}
}

@Article{Liang2018,
author = {Liang, X. San}, 
title = {Causation and information flow with respect to relative entropy}, 
journal = {Chaos: An Interdisciplinary Journal of Nonlinear Science}, 
volume = {28}, 
number = {7}, 
pages = {44}, 
year = {2018},}

@article{heston1993closed,
  title = {A Closed-Form Solution for Options with Stochastic Volatility with Applications to Bond and Currency Options},
  author = {Heston, Steven L.},
  journal = {The Review of Financial Studies},
  volume = {6},
  number = {2},
  pages = {327--343},
  year = {1993},
  doi = {10.1093/rfs/6.2.327}
}

@article{hagan2002sabr,
  title = {Managing Smile Risk},
  author = {Hagan, Patrick S. and Kumar, Deep and Lesniewski, Andrew S. and Woodward, Diana E.},
  journal = {Wilmott Magazine},
  volume = {1},
  pages = {84--108},
  year = {2002}
}

@article{carrsun2007,
  title = {A New Approach for Option Pricing under Stochastic Volatility},
  author = {Carr, Peter and Sun, Jian},
  journal = {Review of Derivatives Research},
  volume = {10},
  number = {2},
  pages = {87--150},
  year = {2007},
  doi = {10.1007/s11147-007-9014-6}
}

@article{grasselli2017,
  title = {The 4/2 Stochastic Volatility Model: A Unified Approach for the Heston and the 3/2 Model},
  author = {Grasselli, Martino},
  journal = {Mathematical Finance},
  volume = {27},
  number = {4},
  pages = {1013--1034},
  year = {2017},
  doi = {10.1111/mafi.12124}
}

@article{gatheral2018rough,
  title = {Volatility is Rough},
  author = {Gatheral, Jim and Jaisson, Thibault and Rosenbaum, Mathieu},
  journal = {Quantitative Finance},
  volume = {18},
  number = {6},
  pages = {933--949},
  year = {2018},
  doi = {10.1080/14697688.2017.1393551}
}

@article{eleuchrosenbaum2019,
  title = {The Characteristic Function of Rough Heston Models},
  author = {El Euch, Omar and Rosenbaum, Mathieu},
  journal = {Mathematical Finance},
  volume = {29},
  number = {1},
  pages = {3--38},
  year = {2019},
  doi = {10.1111/mafi.12173}
}

@article{bekaertwu2000,
  title = {Asymmetric Volatility and Risk in Equity Markets},
  author = {Bekaert, Geert and Wu, Guojun},
  journal = {The Review of Financial Studies},
  volume = {13},
  number = {1},
  pages = {1--42},
  year = {2000},
  doi = {10.1093/rfs/13.1.1}
}

@article{badshah2016,
  title = {Time-varying spillover effects between fear index and equity markets: Evidence from high-frequency data},
  author = {Badshah, Ihsan U. and Bekiros, Spyros and Lucey, Brian M. and Uddin, Gazi S.},
  journal = {Empirical Economics},
  volume = {55},
  number = {3},
  pages = {1259--1284},
  year = {2018},
  doi = {10.1007/s00181-017-1325-x}
}

@article{koopman1931hamiltonian,
  title = {Hamiltonian Systems and Transformation in Hilbert Space},
  author = {Koopman, Bernard O.},
  journal = {Proceedings of the National Academy of Sciences},
  volume = {17},
  number = {5},
  pages = {315--318},
  year = {1931},
  doi = {10.1073/pnas.17.5.315}
}

@article{mezic2005spectral,
  title = {Spectral Properties of Dynamical Systems, Model Reduction and Decompositions},
  author = {Mezi{\'c}, Igor},
  journal = {Nonlinear Dynamics},
  volume = {41},
  number = {1},
  pages = {309--325},
  year = {2005},
  doi = {10.1007/s11071-005-2824-x}
}

@article{liang2022,
    author = {Liang, X. San},
    title = {The causal interaction between complex subsystems},
    journal = {Entropy},
    year = {2022}, volume = {24}, pages={3}, doi = {10.3390/e24010003}
}

@article{navarra2021, title = {Estimation of Koopman Transfer Operators for the Equatorial Pacific SST}, author = {Navarra, Antonio and Tribbia, Joe and Klus, Stefan}, journal = {Journal of the Atmospheric Sciences}, volume = {78}, pages = {1227-1244}, year = {2021}, doi = {0.1175/JAS-D-20-0136.1}}

@article{schmid2010dynamic,
  title = {Dynamic Mode Decomposition of Numerical and Experimental Data},
  author = {Schmid, Peter J.},
  journal = {Journal of Fluid Mechanics},
  volume = {656},
  pages = {5--28},
  year = {2010},
  doi = {10.1017/S0022112010001217}
}

@article{klus2020gedmd,
  title = {Data-driven approximation of the {Koopman} generator: Model reduction, system identification, and control},
  author = {Klus, Stefan and N{\"u}ske, Feliks and Peitz, Sebastian and Niemann, Jan-Hendrik and Clementi, Cecilia and Sch{\"u}tte, Christof},
  journal = {Physica D: Nonlinear Phenomena},
  volume = {406},
  pages = {132416},
  year = {2020},
  doi = {10.1016/j.physd.2020.132416}
}

@article{klus2020kernel,
  title = {Kernel-Based Approximation of the {Koopman} Generator and {Schr\"odinger} Operator},
  author = {Klus, Stefan and N{\"u}ske, Feliks and Hamzi, Boumediene},
  journal = {Entropy},
  volume = {22},
  number = {7},
  pages = {722},
  year = {2020},
  doi = {10.3390/e22070722}
}

@article{granger1969investigating,
  title = {Investigating Causal Relations by Econometric Models and Cross-spectral Methods},
  author = {Granger, Clive W. J.},
  journal = {Econometrica},
  volume = {37},
  number = {3},
  pages = {424--438},
  year = {1969},
  doi = {10.2307/1912791}
}

@article{schreiber2000measuring,
  title = {Measuring Information Transfer},
  author = {Schreiber, Thomas},
  journal = {Physical Review Letters},
  volume = {85},
  number = {2},
  pages = {461--464},
  year = {2000},
  doi = {10.1103/PhysRevLett.85.461}
}

@article{sugihara2012detecting,
  title = {Detecting Causality in Complex Ecosystems},
  author = {Sugihara, George and May, Robert and Ye, Hao and Hsieh, Chih-hao and Deyle, Ethan and Fogarty, Michael and Munch, Stephan},
  journal = {Science},
  volume = {338},
  number = {6106},
  pages = {496--500},
  year = {2012},
  doi = {10.1126/science.1227079}
}

@Article{Liang2014,
author = {Liang, X. San}, 
title = {Unraveling the cause-effect relation between time series}, 
journal = {Physical Review E}, 
volume = {90}, 
number = {5}, 
pages = {052150}, 
year = {2014}, }

@article{runge2019detecting,
  title = {Detecting and quantifying causal associations in large nonlinear time series datasets},
  author = {Runge, Jakob and Nowack, Peer and Kretschmer, Marlene and Flaxman, Seth and Sejdinovic, Dino},
  journal = {Science Advances},
  volume = {5},
  number = {11},
  pages = {eaau4996},
  year = {2019},
  doi = {10.1126/sciadv.aau4996}
}

@article{stips2016causal,
  title = {On the Causal Structure between {CO2} and Global Temperature},
  author = {Stips, Adolf and Mac{\'i}as, Diego and Coughlan, Clare and Garc{\'i}a-G{\'o}rriz, Elisa and Liang, X. San},
  journal = {Scientific Reports},
  volume = {6},
  pages = {21691},
  year = {2016},
  doi = {10.1038/srep21691}
}

@article{docquier2024drivers,
  title = {Drivers of Summer {Arctic} Sea-Ice Extent at Interannual Time Scale in {CMIP6} Large Ensembles Revealed by Information Flow},
  author = {Docquier, David and Massonnet, Fran{\c c}ois and Ragone, Francesco and Sticker, Annelies and Fichefet, Thierry and Vannitsem, St{\'e}phane},
  journal = {Scientific Reports},
  volume = {14},
  number = {1},
  pages = {24236},
  year = {2024},
  doi = {10.1038/s41598-024-76056-y}
}

@article{sun2025causal,
  title = {Causal Pathways Underlying Global Soil Moisture--Precipitation Coupling},
  author = {Sun, Jing and Yang, Kun and He, Xiaogang and Wang, Guiling and Wang, Yong and Yu, Yan and L{\"u}, Hui},
  journal = {Nature Communications},
  volume = {16},
  number = {1},
  pages = {8935},
  year = {2025},
  doi = {10.1038/s41467-025-63999-7}
}

@article{hagan2019time,
  title = {A Time-Varying Causality Formalism Based on the {Liang--Kleeman} Information Flow for Analyzing Directed Interactions in Nonstationary Climate Systems},
  author = {Hagan, Daniel Fiifi Tawia and Wang, Guojie and Liang, X. San and Dolman, A. J.},
  journal = {Journal of Climate},
  volume = {32},
  pages = {7521--7537},
  year = {2019},
  doi = {10.1175/jcli-d-18-0881.1}
}

@article{takaya2025influence,
  title = {Influence of Soil Moisture on Surface Air Temperature in Monsoons},
  author = {Takaya, Y. and Ganeshi, N. G. and Kosaka, Y.},
  journal = {Geophysical Research Letters},
  volume = {52},
  number = {20},
  pages = {e2025GL115760},
  year = {2025},
  doi = {10.1029/2025gl115760}
}

@article{cong2023altered,
  title = {Altered Default Mode Network Causal Connectivity Patterns in Autism Spectrum Disorder Revealed by {Liang} Information Flow Analysis},
  author = {Cong, Jing and Zhuang, Wenwen and Liu, Yunhong and Yin, Shunjie and Jia, Hai and Yi, Chanlin and Chen, Kai and Xue, Kaiqing and Li, Fali and Yao, Dezhong and Xu, Peng and Zhang, Tao},
  journal = {Human Brain Mapping},
  volume = {44},
  number = {6},
  pages = {2279--2293},
  year = {2023},
  doi = {10.1002/hbm.26209}
}

@article{hristopulos2019disrupted,
  title = {Disrupted Information Flow in Resting-State in Adolescents with Sports Related Concussion},
  author = {Hristopulos, Dionissios T. and Babul, Arif and Babul, Shazia'Ayn and Brucar, Leyla R. and Virji-Babul, Naznin},
  journal = {Frontiers in Human Neuroscience},
  volume = {13},
  pages = {419},
  year = {2019},
  doi = {10.3389/fnhum.2019.00419}
}

@article{lu2023causal,
  title = {Causal Interactions and Financial Contagion among the {BRICS} Stock Markets under Rare Events: A {Liang} Causality Analysis},
  author = {Lu, Xunfa and Sun, Jingjing and Guo, Wei and Chang, Ching-Ter},
  journal = {International Journal of Emerging Markets},
  volume = {20},
  number = {1},
  year = {2023},
  doi = {10.1108/ijoem-01-2023-0055}
}

@article{tyrovolas2023information,
  title = {Information Flow-Based Fuzzy Cognitive Maps with Enhanced Interpretability},
  author = {Tyrovolas, Marios and Liang, X. San and Stylios, Chrysostomos},
  journal = {Granular Computing},
  volume = {8},
  pages = {2021--2038},
  year = {2023},
  doi = {10.1007/s41066-023-00417-7}
}

@article{yi2022quantum,
  title = {Quantum {Liang} Information Flow as Causation Quantifier},
  author = {Yi, Bin and Bose, Sougato},
  journal = {Physical Review Letters},
  volume = {129},
  pages = {020501},
  year = {2022},
  doi = {10.1103/physrevlett.129.020501}
}

@article{whaley2000investor,
  title = {The Investor Fear Gauge},
  author = {Whaley, Robert E.},
  journal = {The Journal of Portfolio Management},
  volume = {26},
  number = {3},
  pages = {12--17},
  year = {2000},
  doi = {10.3905/jpm.2000.319728}
}

\end{document}